\documentclass[reprint,superscriptaddress, preprintnumbers, showkeys, nofootinbib]{revtex4-2}
\usepackage{graphicx}
\usepackage{dcolumn}
\usepackage{bm}
\usepackage{xcolor}
\usepackage{amsmath}
\usepackage{amssymb}
\usepackage{booktabs}
\usepackage{orcidlink}
\usepackage{hyperref}
\usepackage[mathlines]{lineno}
\newcommand{\nocontentsline}[3]{}
\let\origcontentsline\addcontentsline
\newcommand\stoptoc{\let\addcontentsline\nocontentsline}
\newcommand\resumetoc{\let\addcontentsline\origcontentsline}
\begin{document}
\title{Phase-inversion Duality in the Percolating Metal-Insulator Transition of a Correlated Oxide}
\author{Rivu Parvez\,\orcidlink{0009-0004-8843-8556}}\thanks{These authors have contributed equally}
 \affiliation{Indian Institute of Science Education and Research Kolkata, Mohanpur, Nadia, West Bengal 741246, India}
\author{Aniket Bajaj\,\orcidlink{0009-0006-4873-0274}}\thanks{These authors have contributed equally}
\affiliation{Indian Institute of Science Education and Research Kolkata, Mohanpur, Nadia, West Bengal 741246, India}
\author{Anudeep Tullibilli\,\orcidlink{0009-0001-4174-1812}}
\affiliation{Centre for Nanoscience and Engineering, Indian Institute of Science, Bengaluru 560012, India}
\author{Pavan Nukala\,\orcidlink{0000-0002-3988-4224}}
\affiliation{Centre for Nanoscience and Engineering, Indian Institute of Science, Bengaluru 560012, India}
\author{Bhavtosh Bansal\,\orcidlink{0000-0002-7003-5693}}\email{bhavtosh@iiserkol.ac.in}
\affiliation{Indian Institute of Science Education and Research Kolkata, Mohanpur, Nadia, West Bengal 741246, India}
\date{\today}
\begin{abstract}
Correlation-driven metal-insulator transitions in metal oxides have been studied for decades. Typically, the resistance across the hysteretic transition changes by orders of magnitude within a narrow temperature window. Here, the insulating and the metallic phases coexist, with the metallic fraction continuously increasing as the temperature is raised. We have studied percolation in thin film VO$_2$ across this transition, monitoring both the sample resistance and the metallic phase fraction. The nucleation pathways are sensitive to the temperature sweep rate with hysteresis in the conductivity versus the phase fraction plots measured during heating and cooling. These plots show a clear manifestation of the duality of the two-dimensional conductivity on account of their high symmetry. The cooling (metal-insulator)  and the heating (insulator-metal) transitions show Keller-Dykhne-Mendelson phase-inversion relationship, as if occurring on Sykes-Essam matching lattices. The Efros-Shklovskii-Straley scaling collapse of the data indicates a critical percolative transition, despite the hysteresis. The experiments are reproduced with simulations of a square lattice resistor network with correlated disorder. Our work highlights how the ill-understood spinodal nucleation can be connected to correlated percolation and is a step toward elucidating the percolative conduction in neuromorphic Mott switching devices.
\end{abstract}
\maketitle
\stoptoc
The first-order insulator-metal transitions in correlated electron systems \cite{Imada-Fujimori-Tokura} such as manganites \cite{Zhang_Mangannite_Science, Lai_Science}, nickelates \cite{Gomes_2024, Satyaki_pre, Post_NatPhys}, and vanadates \cite{McLeod_NatPhys, Qazilbash_2011, Liu2016, Sharoni2008, Qazilbash_Science2007, Tapas_prl} are spectacular---the insulating phase resistance can change over many orders of magnitude in a small temperature window or on the application of a voltage stimulus. Although the microscopics can significantly differ---e.g. VO$_2$ has a ``Mott-Peierls''and NdNiO$_3$ a ``charge-ordered'' transition \cite{fn_microscopics}---the physical manifestations of the transition are remarkably similar \cite{McLeod_NatPhys, Zhang_Mangannite_Science, McLeod_NatPhys, Qazilbash_Science2007}. 
The transition is strongly hysteretic and is usually accompanied by a structural transformation as well, sharing phenomenology with athermal martensites \cite{Planes-Saxena-book}. A body of empirical work using scanning probe and imaging techniques \cite{Jespen2006, Rozen_APL2006, Koughia_JVSTA, Lai_Science, Gomes_2024, Choi1996, Lin2022} has established that these transitions proceed via two-phase coexistence \cite{Sternbach2024, Qazilbash_Science2007, McLeod_NatPhys, Qazilbash_2011, Liu2016, Dagotto_book}. 

Naturally, on the account of the very high conductivity contrast between the two phases, one expects percolation physics at play \cite{Uehara_nature, Jespen2006, Matthias2021, Rozen_APL2006, Koughia_JVSTA, Lai_Science, Gomes_2024, Lin2022, Gu_JAP2022, Persky_NatComm}. But the nature of the percolation transition has remained contentious because nucleation and phase ordering under deep supersaturation (viz., large thermal or voltage hysteresis) are ill-understood. Spinodal nucleation \cite{Klein_LookmanPRL2002, Monette_1994, Binder1984, Klein2007} is theoretically expected to yield ramified structures and proceed following critical Allen-Cahn dynamics \cite{Binder1984, Klein2007, Tapas_prl}. This is quite unlike what is expected from the diffusion-governed nucleation in the classical theory. Experimentally, the evidence seems ambivalent. For VO$_2$, there are reports for phase nucleation similar to the usual liquid-solid transition \cite{Lin_VO2_PRL2022}, as well as for evolution via extended structures similar to the Ising spins at criticality \cite{Qazilbash_Science2007, Liu2016} with power-law cluster-statistics. In the latter case it is at least established that spatially uncorrelated (i.e., Bernoulli) percolation \cite{Sharoni2008, Wang-Schuller2015, Liu2016, Burgy-Dagotto2003} does not explain experiments quantitatively. It has been further speculated that the percolation transition is discontinuous, given that the underlying metal-insulator is strongly first-order  \cite{Burgy-Dagotto2003}. Related to this is the possibility that carrier delocalization across the metallic network (via Joule heating or kinetic-energy gain) may feed back on local phase stability, so that connectivity and the local transition are determined self-consistently \cite{Dagotto_book, Burgy-Dagotto2003, Tan-Dobrosavljevic, Majumdar, Moire_percolation, Tranquada2024, Szabo2020PRL, DobrosavljevicPRB2020, Szabo}. 

There is also an immense practical interest, in VO$_2$ especially, for using the two-state behavior associated with the metal-insulator transition for neuromorphic computing \cite{delValle_Nature, NatPhysRev2020, VO2_ThermalReservoir2024, Pavan_Review2024, Galloni_PNAS2024, Kim_NeuroAdvElMat2024, Schofield_AdvMat2023, Oh_NatNanotechnol2021}. Thus understanding the phase nucleation and its relationship with the device conductivity is an essential aspect of modeling such switching ``neurons.'' 

\begin{figure}[!t]
    \centering
    \includegraphics[width=0.48\textwidth]{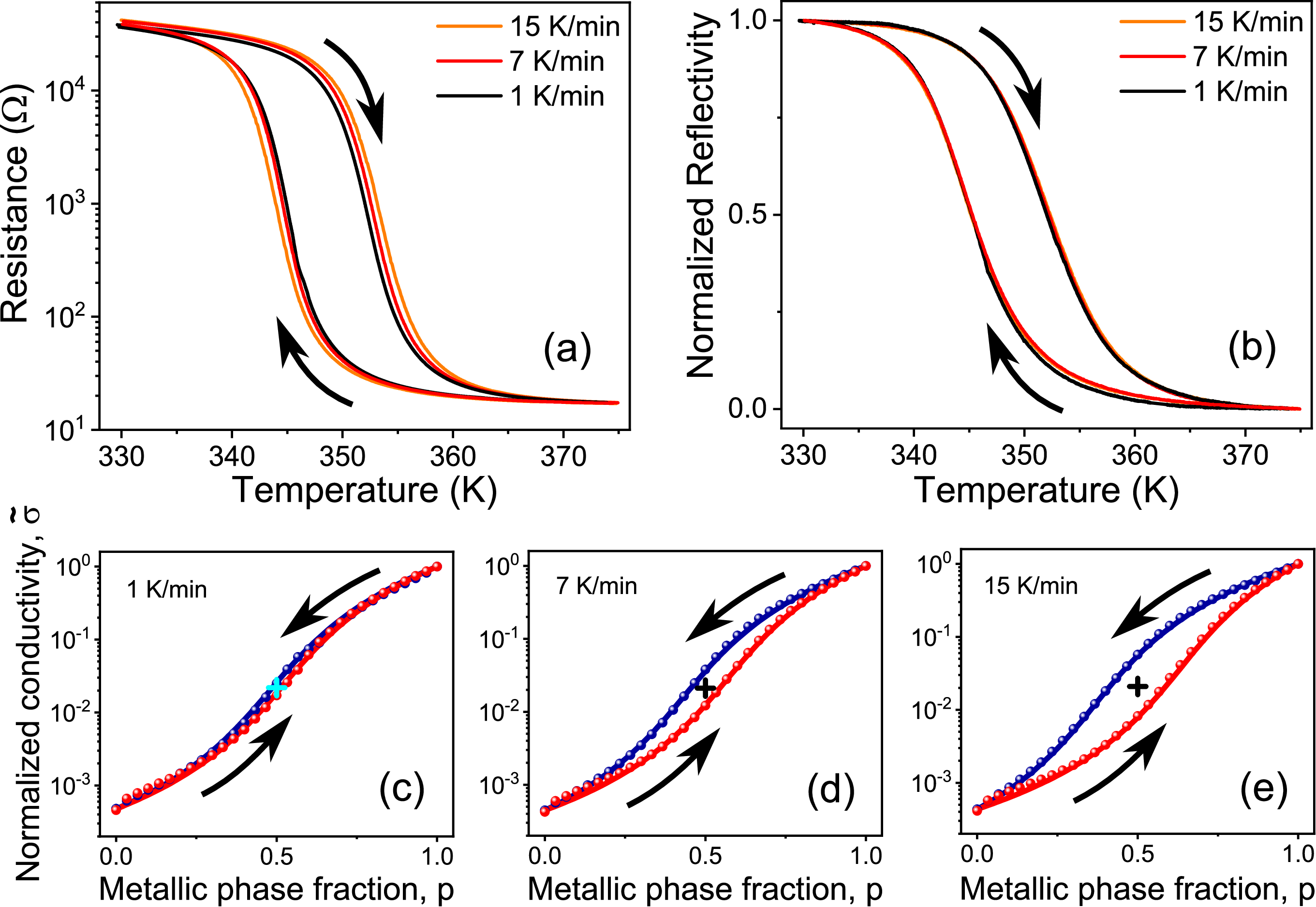}
    \caption{Insulator-metal transition in a $\approx 40$ nm VO$_2$ film, for temperature scanning rates of $1$, $7$, and $15$ K/min, simultaneously monitored via (a) the sample resistance and (b) optical reflectivity. As the sample reflectivity (suitably scaled) directly measures the metallic phase fraction $p$, in (c)--(e) the normalized conductivity $\tilde{\sigma} (p, h)$ is plotted. The transition pathways while cooling and heating are different but appear to coincide in the quasistatic limit. Solid lines in (c--e) are fits to the generalized effective medium equation [Eq. \ref{Eqn:GEM}] \cite{McLachlan1990}. Although underplayed here, the unexpectedly good match may be useful in the device physics context. }
    \label{Fig1}
\end{figure}

In this Letter, we address these questions via a number of  observations regarding the percolating conductivity across the thermally-induced insulator-metal transition in VO$_2$. We infer that the mixed-phase conductivity is a sensitive probe of the nucleation pathway, which is dependent on the rate of cooling. For a very thin film sample, the experimental data unexpectedly show high degree of symmetry that is predicted by the classic duality relations for two-dimensional conductivity tensor \cite{Sahimi_book2023, Torquato, Keller, Dykhne, Mendelson_75}. This has led us to the discovery of the phase interchange symmetry between the metal-insulator (cooling) and insulator-metal (heating) transition. 

Figure 1 (a) shows the temperature dependence of the simultaneously measured sample resistance (4-probe Van der Pauw geometry \cite{vanderPauw}) and (b) the optical reflectivity at 521 nm as the temperature is swept up and down across the metal-insulator transition at different rates. The small rate-dependent change in the hysteresis width is well-known in such transition metal oxides \cite{Tapas_prl,Satyaki_pre}.

The sample resistance, as the metallic phase fraction $p$ continuously changes with temperature, results from the percolative transport through the inhomogeneous two-phase medium of metallic and insulating regions of conductivity $\sigma_M$ and $\sigma_I$ respectively. The sample reflectivity at high optical frequencies, on the other hand, is simply the weighted contributions of the metallic and the insulating reflectivities \cite{Koughia_JVSTA, Rozen_APL2006, Kalcheim2019, Javier2021, Ozan2021}. We can thus plot the data of Fig. 1 (a, b) as metallic phase fraction $p$ versus the measured conductivity $\sigma(p, \sigma_M, \sigma_I)$. This can be done  by eliminating the common variable (temperature) and by converting the sample reflectivity to the metallic phase fraction, scaled to the values at the two ends of the hysteresis loop where $p$ is presumed to be $0$ and $1$, respectively. 

Since the linear-response-conductivity is a homogeneous function of degree one, $\sigma(p, \sigma_M, \sigma_I) =\sigma_M\tilde{\sigma}(p, h)$, where $h=\sigma_I/\sigma_M$. As $\sigma_M$ acts to only scale the units, we plot the dimensionless $\tilde{\sigma}(p, h)$ in Fig. 1 (c--e) and the rest of the Letter. $h\approx 4.7\times 10^{-4}$ and slightly dependent on the thermal scan rate. For simplicity of the analysis, we have assumed $h$ to be temperature independent in the hysteresis window (330--374 K).

In Fig. 1 (c--e), $\tilde{\sigma}(p, h)$ depends on the temperature scan rate and  $\tilde{\sigma}(p, h)$ makes a ``hysteresis loop" between up and down thermal sweeps. The loop seems to close on the approach to the quasistatic limit. We emphasize that even at our highest temperature sweep rate of 15 K/min, we are in the dc transport regime. The sweep rate dependence is a manifestation of a change in the phase nucleation pathway across the transition. 

The solid lines in Fig. 1 (c--e) depict the two-parameter fits to the McLachlan's generalized effective medium theory \cite{McLachlan1990, McLachlan1988, Sarikhani_ApplPhysRev2022, fn_McLachlan, SupplMat} formula 
\begin{equation}\label{Eqn:GEM}
(1-p)\frac{h^{1/t}-\tilde{\sigma}^{1/t}}{h^{1/t}+C\tilde{\sigma}^{1/t}}+p\frac{1-\tilde{\sigma}^{1/t}}{1+C\tilde{\sigma}^{1/t}}=0.
\end{equation}
The fit is remarkable for being able to describe the data in the full range $0\leq p\leq 1$. The complete data set [Fig. 2 (a)] needed only one global fitting parameter (the exponent $t=2.25$) and the pair of curves measured while cooling  and heating for a given thermal sweep rate $R$ needed only one additional parameter $p_c$, interpreted as the percolation threshold. $C=(1-p_c)/p_c$. If $p_{c1}$ is the fitted threshold for the cooling curve measured with the scan rate $R$, then $p_{c2}=1-p_{c1}$ fits the heating curve ({\it vide infra}). We emphasize that the generalized effective medium theory is an empirical theory \cite{SupplMat} and the more microscopically motivated formulations \cite{Bergman-Stroud, Landauer1978}  (e.g., Maxwell-Garnett's and Bruggeman's) do not fit the data and do not have this symmetry \cite{Choy_Book}. 

\begin{figure}[!t]
    \centering
    \includegraphics[width=0.48\textwidth]{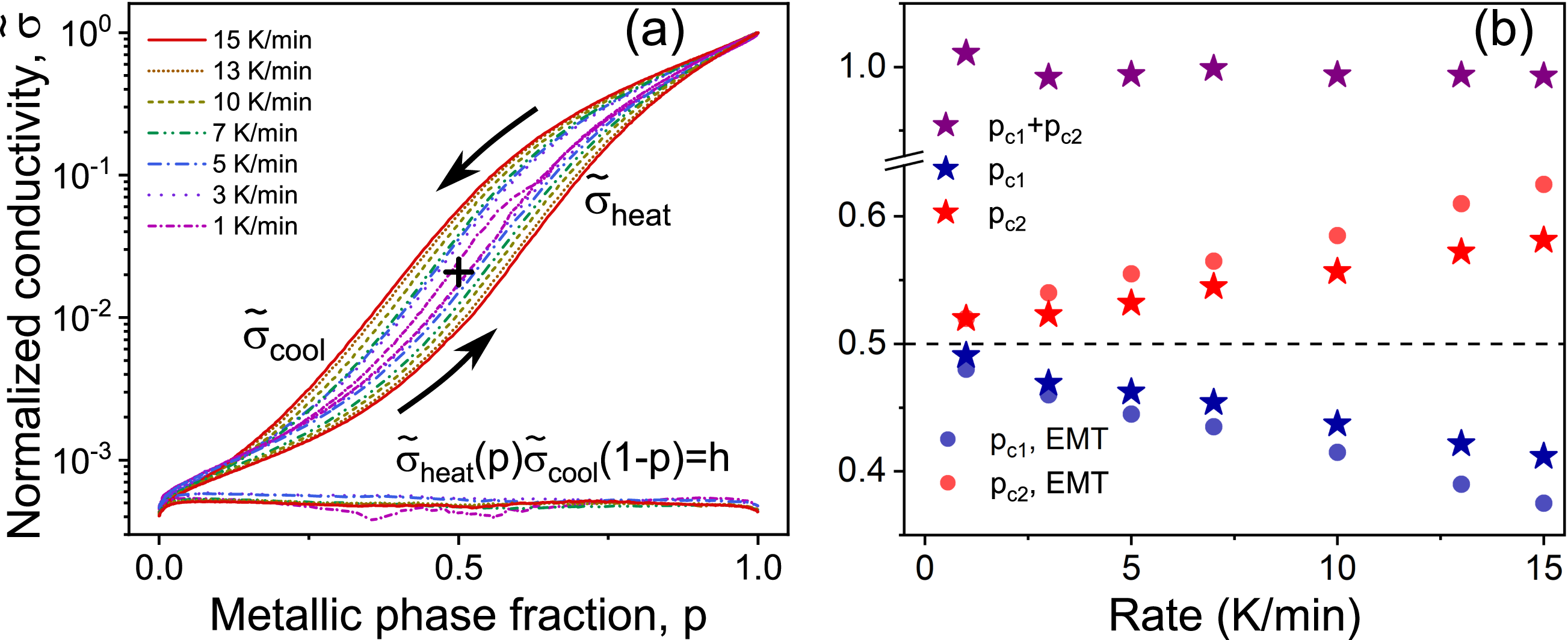}
    \caption{(a) $\tilde{\sigma}(p)$ for seven temperature sweep rates. The cooling-heating  gap increases with the sweep rate. Note the symmetry around the point ($0.5$, $\sqrt{h}$), marked $+$. The manifestation of the phase-reversal symmetry [Eq. \ref{Eqn:PhaseInterchange}] between the cooling and heating data is also shown. (b) The percolation threshold $p_c$ of the data in (a) inferred from the relationship $\tilde{\sigma}(p_c)=\sqrt{h}$. The percolation thresholds for the non-coinciding cooling and heating curves are labeled as $p_{c1}$ and $p_{c2}$. The generalized effective medium theory also fits very well. Here we fixed $p_{c2}=1-p_{c1}$, effectively fitting two independent curves with the same parameters.}
    \label{Fig2}
\end{figure}

\noindent
\underline{{\it Duality and phase-interchange symmetry}}.---Fourteen curves measured at seven different temperature scan rates---six of them were already shown in Fig. 1---are plotted in Fig. 2 (a). Note the 
logarithmic scale on the y axis and the symmetry around the point $(p,\tilde{\sigma})=(0.5, \surd{h})$, marked by ``$+$.''  This $180^o$ rotation symmetry between the heating and cooling curves for a given scan rate implies   
\begin{equation}\label{Eqn:PhaseInterchange}
\tilde{\sigma}_{heat}(p,h)\cdot\tilde{\sigma}_{cool}(1-p,h)\approx h.     
\end{equation}
The realization of this relationship can be seen as the nearly flat line at the bottom of Fig. 2 (a). 

In Eq. 2, we have a manifestation of the phase-interchange duality relationship--originally given by Keller \cite{Keller} and later generalized by Dykhne \cite{Dykhne} and Mendelson \cite{Mendelson_75}-- that should hold for {\em two-dimensional two-phase random isotropic} media \cite{Sahimi_book2023, Torquato, Bergman-Stroud, Berlyand-Golden, SupplMat}. The duality symmetry implies that the product of the conductivities of such a random isotropic medium and its phase-interchanged counterpart equals the product of individual phase conductivities (see Supplemental Material \cite{SupplMat} for details). Thus the nearly flat line in Fig. 2 (a) implies that the heating and cooling transitions obey duality, viz., they proceed through statistically equivalent microstructures with the role of metallic and insulating regions interchanged.

Furthermore,  $\tilde{\sigma}_{cool}(p)$ and $\tilde{\sigma}_{heat}(p)$ seem to individually fold onto themselves in the quasistatic limit of small temperature scan rates \cite{fn_evolution}, suggesting an approach to self-duality. For a self-dual medium $\tilde{\sigma}(p=1/2,h)=\surd{h}$, which corresponds, in normalized units, to the geometric mean $\sqrt{\sigma_I\sigma_M}$. 

\begin{figure}[!t]
    \centering
    \includegraphics[width=0.45\textwidth]{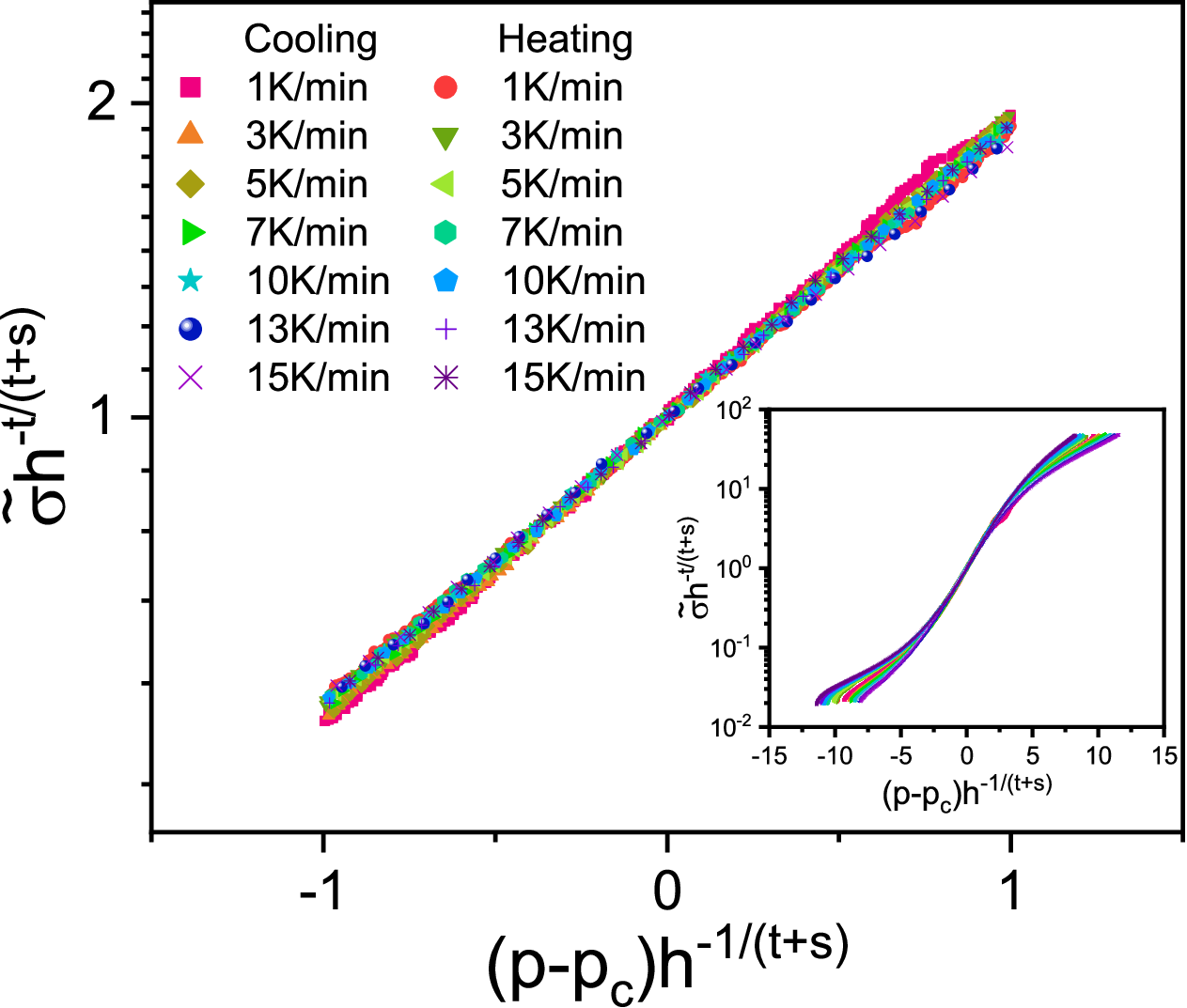}
    \caption{Efros-Shklovskii-Straley scaling \cite{Straley_JPhys1976, Straley_PRB1977, Efros-Shklovskii_76} collapse in the range $\Delta (p-p_c)\approx h^{1\over t+s}$ of the data shown in Fig. 2(a). $t=s=1.3$. $p_c$ was determined from the condition $\tilde{\sigma}(p_c,h)=\surd{h}$.  Inset shows the scaled data in the entire range.}
    \label{Fig3}
\end{figure}
\noindent
\underline{{\em Efros-Shklovskii-Straley scaling}}.---Given that the two phases are metallic and insulating respectively, it is natural to continue the discussion within the framework percolation theory \cite{ Rozen_APL2006, Burgy-Dagotto2003, Lai_Science} adapted to the context of electrical conductivity \cite{ Straley_PRB1977, Straley_JPhys1976, Efros-Shklovskii_76, Hughes,  Bergman-Stroud}. While the percolation threshold is a genuine critical point, clearly, a two-phase heterogeneous medium with both phases having finite conductivity (finite $h$) has no singularities in $\tilde{\sigma}(p, h)$. An analogy with the magnetic phase transition \cite{Stanley_RMP} can be made \cite{Persky_NatComm, Straley_JPhys1976, Straley_PRB1977, Efros-Shklovskii_76} with $\tilde{\sigma}(\epsilon, h)$ mapped to $M(\tau, H)$, viz., $\tilde{\sigma}\leftrightarrow M$, $\epsilon \leftrightarrow \tau$, and $h \leftrightarrow H$. Here $\epsilon=p-p_c$, $\tau=(T-T_c)/T_c$, and $H$ is the magnetic field. Furthermore, the scaling relationship also implies \cite{Efros-Shklovskii_76} that at the percolation threshold $p_c$, $\sigma(p_c,\sigma_M, \sigma_I)\sim\sigma_Mh^u$. In two dimensions, this becomes $\sigma(p_c,\sigma_M, \sigma_I)\sim\sqrt{\sigma_M\sigma_I}$ or $\tilde{\sigma}(p_c,h)\sim\surd{h}$ because (See also \cite{Berlyand-Golden}) now the exponent $u=t/(t+s)=1/2$ as $s=t$ ($\approx 1.3$) \cite{Straley_PRB1977, Clerc_1990}. $p_c$ for the curves in Fig. 2(a) is shown in Fig. 2 (b). Note that the inferred thresholds $p_{c1}$ and $p_{c2}$ for each heating-cooling pair obey  $p_{c1}+p_{c2}\approx 1$ and are consistent with the generalized effective medium theory fits in Fig. 1 (c--e). 

In Fig. 3, the data of the Fig. 2 (a) are plotted with scaled variables \cite{Hughes, Straley_JPhys1976, Straley_PRB1977, Efros-Shklovskii_76}. Excellent scaling collapse is observed in the critical window $(p-p_c) h^{-1\over t+s}\in [-1, 1]$ as predicted \cite{Snarskii-Book}, with $t=s=1.3$.

\noindent
\underline{{\em Two-component resistance network}}.---Consider again the high symmetry point $(p, \tilde{\sigma})=(0.5, \surd{h})$ in Fig. 2 (a). We recall that bond percolation in a two-dimensional square lattice \cite{fn_2D} is self-dual \cite{Hughes, Grimmett-book, Efros-MirBook}, implying that the percolation threshold $p_c=1/2$. The extension of the bond percolation problem \cite{Stauffer_book, Grimmett-book, Efros-MirBook} to the effective conductivity of a random resistor network on the square lattice further yields $\tilde{\sigma}(p_c)=\surd{h}$. Therefore, under the simplifying assumption of a discrete lattice, a square random resistor network may be a good starting point for understanding the results of Fig. 2 (a). 

Quite remarkably, Fig. 2 (b) provides an independent motivation for the mapping to the square lattice because the inferred percolation thresholds seem to obey the Sykes-Essam matching lattice condition \cite{sykes1963percolation, Isichenko, Grimmett-book}  $p^{cool}_{c}+p^{heat}_{c}= 1$, implying that the percolation transitions while cooling and heating essentially occur on phase-interchanged dual lattices \cite{{Footnote_Match_Lattice}}. This is found to be true for estimates of the percolation thresholds $p_{c}$ from the scaling \cite{Efros-Shklovskii_76} condition $\tilde{\sigma}(p_c)\approx\surd{h}$, as well as the generalized effective medium theory \cite{SupplMat}. 

Let us thus consider a resistance network on a square lattice \cite{Kirkpatrick_RMP, Kirkpatrick1971, GreenFnRandRes, Webman-Jortner-Cohen} where bonds with conductivity $\sigma_M$ randomly occupy a phase fraction $p$ in an uncorrelated manner. The rest of the bonds have conductivity $\sigma_I$. Although the simulations also pass through $(p, \tilde{\sigma})=(0.5, \surd{h})$ (as the problem is self-dual), the overall effective conductivity [Fig. 4(a)] does not at all otherwise match the experiment. Thus, even though the nucleating structures close to the spinodals are expected to be ramified \cite{Monette_1994}, the metallic inclusions occupying a phase fraction $p$ in the insulating matrix (and vice versa) are not simply spatially uncorrelated binary random variables. For the latter case, one would expect the conductivity to be a state variable with $p$ \cite{Straley_PRB1977} and departure from this symmetry is a result of spatial correlations during the phase transformation. The random resistance network cannot explain any of the results \cite{Sharoni2008, Wang-Schuller2015}. Even under deep supersaturation the phase nucleation and growth evidently proceeds via correlated clusters.

In Fig. 4(b), the simulations are now made to match the experimental data, by trial and error, cherry-picking the location of the metallic bonds. Starting from $p=0$, the metallic bonds are added so that one continuously reproduces the experimental $\tilde{\sigma}_{heat}(p,h)$ curve and vice versa for the $\tilde{\sigma}_{cool}(p,h)$ data. Typical configurations for different phase fractions are also shown in Fig. 4(b). The insulator-to-metal transition at $p<<0.5$ starts with compact metallic inclusions in an insulator matrix and ends with extended thread-like remains of the insulator region resulting from the coalescence of the metallic regions at $p>>0.5$. Thus the topology at $p$ and $1-p$ is very different and the phase-inversion symmetry manifests in the metal-to-insulator transition going along the reversed path, when $p>>0.5$ has compact insulating inclusions in a metallic matrix.
\begin{figure}[!t]
    \centering
    \includegraphics[width=0.48\textwidth]{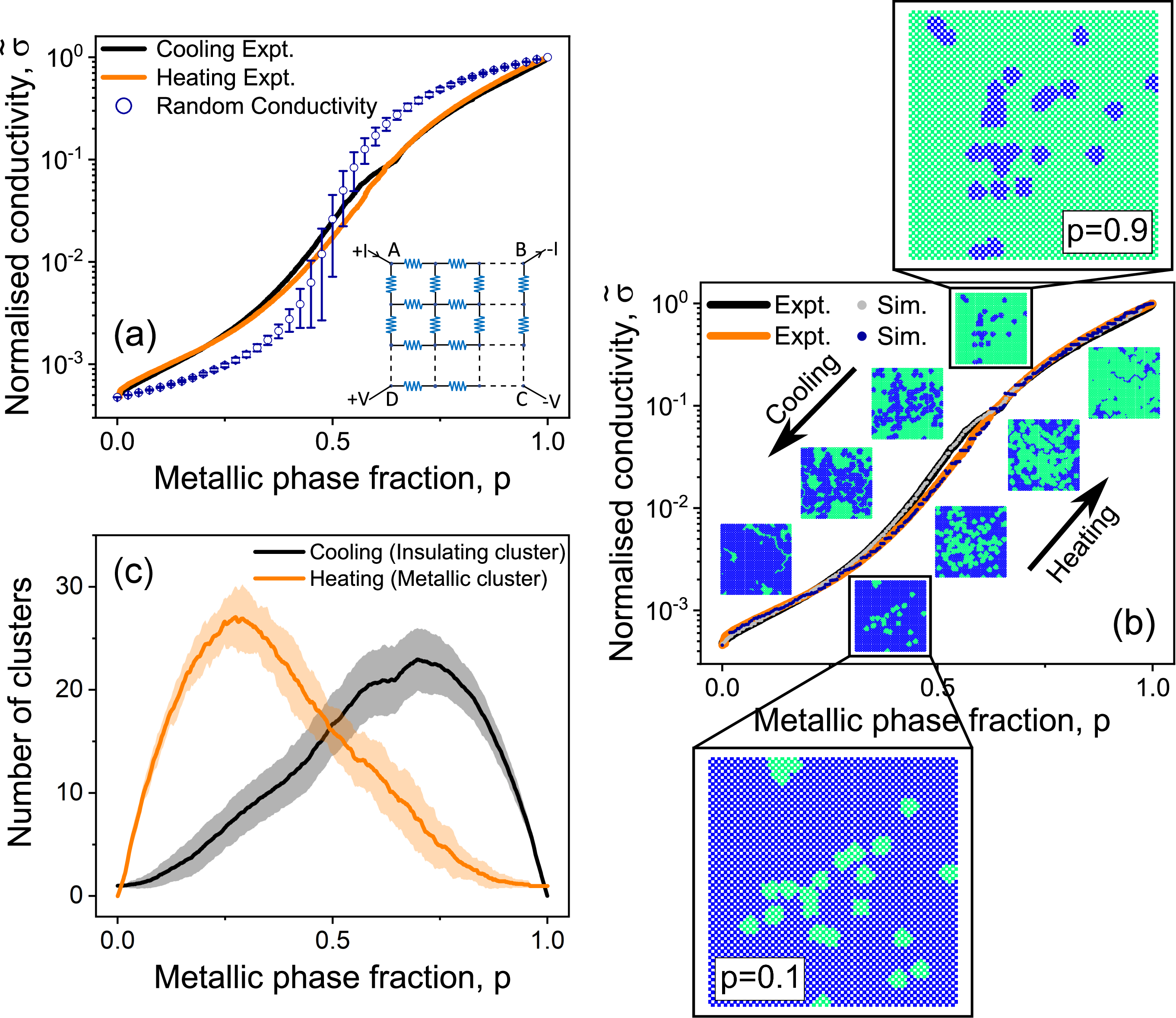}
    \caption{(a) Experimental conductivity $\tilde{\sigma}(p, h)$ at 1 K/min compared with the simulation of the spatially uncorrelated random resistor network $\sigma_{_{{RR}}}(p, h)$  on a square lattice, which is equivalent to a bond percolation problem. Error bars show the standard deviation of $10^4$ runs on a $40\times 40$ lattice \cite{SupplMat}. While self-duality of the square lattice is evident as $\sigma_{_{RR}}$ symmetrically passes $(0.5, \surd{h})$, note the overall mismatch with the experimental data due to the neglect of the spatial correlations. (b) The simulation is made to match the experimental data via trial and error. Actual simulation snapshots at $p=0.1$, $0.4$, $0.6$, and $0.9$ are also shown. Phase inversion symmetry is qualitatively apparent as the  metallic clusters at $p=0.1$ while heating look like the insulating clusters at $p=0.9$ during cooling. (c) $p$ dependence of the number of clusters. Solid lines show the mean of $>100$ simulations and shaded highlight the standard deviation. 
    }
    \label{Fig4}
\end{figure}

The pictures do seem to (qualitatively) vindicate Eq. \ref{Eqn:PhaseInterchange}. Fig. 4 (c) shows another rough visualization---the average number of metallic clusters while simulating the $1$ K/min heating curve is similar to the average number of insulating clusters for the cooling curve, with $p\rightarrow (1-p)$. We also note the similarity of Fig. 4 (c) to published data [Fig. 4 (a) of Ref. \onlinecite{Lin2022}] on the number of clusters in V$_2$O$_3$ obtained from direct imaging. 

Despite the quasistatic curves [Fig. 1 (c)] apparently approaching self-duality, we do not actually observe this phase-inversion symmetric percolation, but duality is only manifested between a pair of curves [cf. Eq. \ref{Eqn:PhaseInterchange} and Fig. 2 (a)]. Note that the lattice sizes ($40\times 40$) and statistics ($\gtrsim 100$ runs) are limited because Fig. 4 (b) attempts an inverse problem corresponding to very rare configurations. The effect of small lattice size is partially offset and isotropy is imposed, we hope, by averaging two perpendicular conductivity measurements with four point contacts on the periphery, as in the Van der Pauw geometry \cite{SupplMat, vanderPauw}.

In the {\it End Matter} we show that hysteresis and the phase inversion symmetry can be recovered when {\it finite-sized} patches of resistors (instead of a single resistance) are randomly added. Beyond reproducing these two striking features, this scheme does not yield a quantitative match with Fig. 2 (a). 

Despite the intuitively agreeable images [Fig. 4 (b)], it is not clear if our resistance network, viz.,  bond percolation on a square lattice, indeed captures the essence of the problem where quantum effects may also be important.  It must thus be taken only as a first attempt to understand the observations. Going beyond the uncorrelated random resistor problem opens up a host of possibilities, including continuum percolation (e.g., Refs. \onlinecite{Halperin-Feng-Sen1985, Berlyand-Golden} discuss some differences for the two-dimensional continuum), correlated percolation, and first-order percolation.  

The underlying electron correlation-driven insulator-metal transition of VO$_2$ is, of course, unambiguously first-order; it shows thermal hysteresis and latent heat. While the percolation process is itself a manifestation of the {\it same} metal-insulator transition in the behavior of the conductivity, we emphasize that percolation is not at all constrained to be of first-order (abrupt) on this account \cite{fn1}. On the contrary, continuous percolation is naturally accommodated by the 
phase coexistence that the insulator-metal transformation, being first-order, would usually go through. The scaling collapse [Fig. 3] also strongly suggests critical (continuous) percolation. 
 
We have throughout relied on the assumption of the strict separation of the microscopic length scales (that determine the underlying insulator-metal transition) and the mesoscale current pathways through the metallic domains (that rely on classical electromagnetics without quantum interference) such that the percolation physics is not coupled to the microscopic Hamiltonian. The breakdown of this assumption has interesting consequences in the context of Mott physics \cite{Szabo2020PRL, Tan-Dobrosavljevic, Moire_percolation, Majumdar, Burgy-Dagotto2003} as well as other two dimensional electron gases where (Anderson) localization physics may be important. Nevertheless, the similar phenomenology (phase coexistence, hysteresis, athermal behavior) across rather disparate systems does point to  absence of significant crosstalk across scales. Perhaps a more universal mechanism coupling the nucleation and (correlated) percolation physics across different length scales 
involves elastic degrees of freedom \cite{Ahn-Lookman, littlewood_Nature2019}. Long-range strain fields \cite{Klein_LookmanPRL2002} seem to be the common thread across the many solid state phase transitions that show hysteresis \cite{Liang_James2020Natcomm}. 

\noindent
\underline{{\em Conclusions}}.---We have observed manifestations of number of celebrated results of mathematical percolation theory in the context of {\em correlated percolation} across the metal-insulator transition in VO$_2$. The forward (metal$\rightarrow$insulator) and the backward (insulator$\rightarrow$metal) transitions appear to share between them dual lattice percolation and  phase interchange relationship to a very high degree. This is perhaps surprising given the difference in the crystal structures and the dissipation (internal friction) between parent and the nucleating phases during the cooling and the heating transitions. We thus infer that the percolation physics manifests only at the mesoscale, which is also independently suggested by the fact that $\sim 40$ nm film has an effective two-dimensional conductivity. The observed scaling collapse seems to rule out first-order percolation; the hysteresis-like curves [e.g., Fig. 2] probably only indicate different pathways for the forward and the backward transitions. The percolation pathways are also dependent on the temperature scan rates, while retaining these symmetries in each case. 

The results highlight the connection of correlated percolation to unresolved problem of phase nucleation under deep supersaturation, close to the spinodals. The issue is also technologically relevant as electronic devices based on such metal-insulator transitions are being widely studied for non-standard computing. 
\begin{acknowledgments}
This work was partly supported by the SERB, Department of Science and Technology, Government of India via the grant CRG/2022/008662, CRG/2022/008885. RP acknowledges University Grants Commission for Junior Research Fellowship. AB acknowledges Indian Institute of Science Education and
Research Kolkata for his fellowship. BB acknowledges many discussions with Pradeep Mohanty and the former group members---Tapas Bar, Satyaki Kundu, Shubhrangshu Biswas, and Shankhadeep Man for preliminary work on the different aspects of this problem. All the authors acknowledge the usage of micro nano characterization facility (MNCF) and national nanofabrication center (NNFC) at the Center for Nanoscience and Engineering (CeNSE), IISc Bengaluru.
\end{acknowledgments}

\section*{Data Availability Statement}
The data that support the findings of this study are
openly available at Zenodo (\textcolor{blue}{\href{https://doi.org/10.5281/zenodo.24921672}{https://doi.org/10.5281/zenodo.24921672}}), Ref \cite{Zenodo_data}.


\onecolumngrid
\section*{End Matter}\label{EndMatter}
\twocolumngrid
\begin{appendix} 
  \setcounter{figure}{0}  
 \renewcommand{\thefigure}{EM\arabic{figure}}
 \setcounter{equation}{0}
\renewcommand{\theequation}{EM\arabic{equation}}
\section*{Experimental details}
 \begin{figure}[!t]
    \centering
    \includegraphics[width=0.48\textwidth]{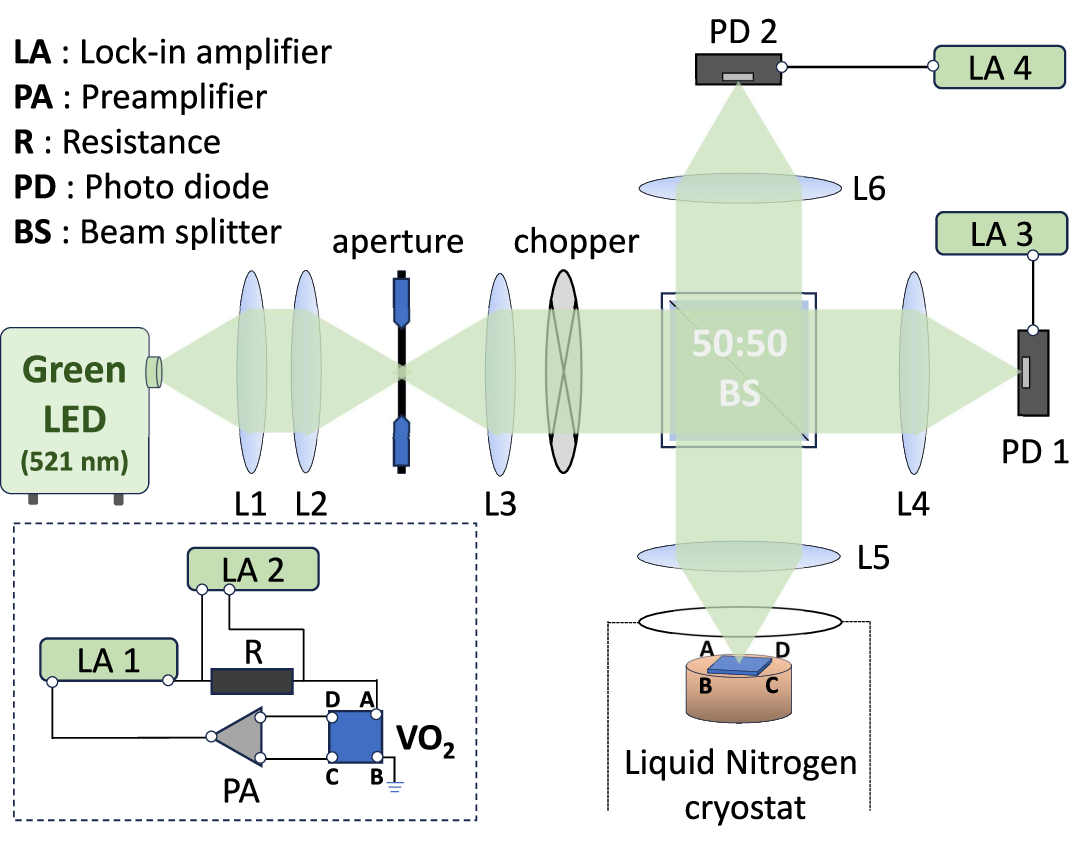}
    \caption{Schematic of experimental setup for simultaneous measurement of resistance and reflectivity in VO$_2$ using 4 lockin amplifiers.}
    \label{Fig1_EM}
\end{figure}

The exceptionally clean measurements [Fig. 1] over the large dynamic range ($h\approx 4.7\times 10^{-4}$) were accomplished using the arrangement shown in Fig. \ref{Fig1_EM}. Two lockin amplifiers were used for the measurement of the temperature dependence of the resistance with the sample in a $4$-probe van der Pauw configuration \cite{vanderPauw}. The sample voltage was monitored across a $100$ M$\Omega$ input impedance voltage preamplifier and the sample current via the voltage drop across a $5.2$ k$\Omega$ resistance (Fig. \ref{Fig1_EM}) were measured by two lockin amplifiers locked to the same reference of $\approx 9$ Hz. A $521$ nm LED source that was modulated at a similarly low frequency and the sample reflectivity and the LED intensity were simultaneously monitored using two amplified photodiodes (PD $2$ and PD $1$ respectively) measured using another two lockin amplifiers. The measurements were done in a liquid nitrogen-cooled cryostat capable of precise temperature ($\pm 10$ mK) control and linear temperature ramps (up to $20$ K/min) \cite{Bajaj2026}.

 \begin{figure}[!h]
    \centering
    \includegraphics[width=0.45\textwidth]{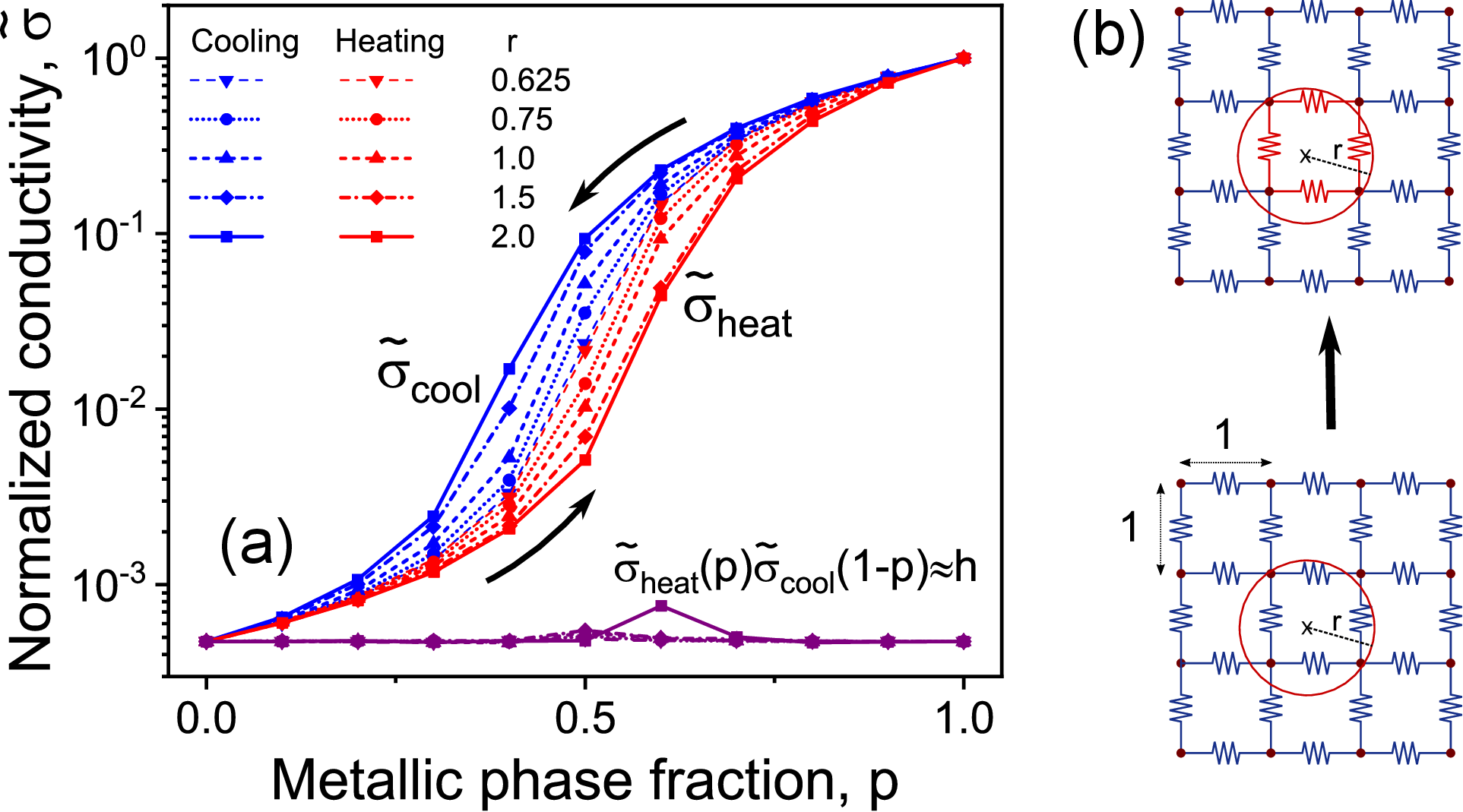}
    \caption{(a) Conductivity of a $100 \times 100$ resistor network with spatially correlated disorder, with correlation radii $r=0.625, 0.75, 1.0, 1.5, 2.0$, in units where the adjacent nodes in the network are at distance $1$. $r$ defines the radius of a circular region in which the state (metallic or insulating) of all resistors whose midpoints fall inside the circle is simultaneously altered without affecting the resistors which are already been altered earlier. The conductivity curves for ``heating'' and ``cooling'' show increasing hysteresis with larger $r$, indicating memory effects due to spatial correlation. The phase-inversion symmetry between heating and cooling branches is shown (purple). (b) Illustration of the correlation scheme while heating: insulating resistors inside the red circle (centered at position indicated by X) are converted to the metallic phase. }
    \label{Fig2_EM}
\end{figure}
\section*{Simulations with systematically generated correlated percolation}
We show here that the hysteresis and the phase interchange symmetry between the  $\tilde{\sigma}$ versus $p$ cooling and the heating curves  [Fig. 2 (a)] can be {\it qualitatively} reproduced in the random resistor network by introducing a spatial correlations via a simple algorithm [Fig. \ref{Fig2_EM}]. Unlike the standard (Bernoulli) percolation model where the resistors are assigned independently at random, we introduce spatial correlations by selecting a circle of radius $r$ centered at a random location in the grid. For example, while constructing the heating curve, we begin with all resistors in the insulating phase. Circles are then sequentially placed at random positions, and every insulating resistor whose midpoint lies within this circle is changed to a metallic. The circles are allowed to overlap, but the resistors that have already been flipped remain unchanged. An illustration of the algorithm is shown in the inset of Fig. \ref{Fig2_EM}. The blue resistors are in insulating phase and the red ones are in metallic phase. 

The resulting heating and cooling conductivity curves exhibit pronounced hysteresis, which becomes more significant as the correlation radius $r$ increases. Note that, for small $r$ the heating and cooling curves nearly overlap. If we decrease $r$ further ($r<1/2\sqrt{2}$), the circle centered at any position can accommodate at most one resistor, effectively producing completely uncorrelated (random) distribution of resistors, as already described in Fig. \ref{Fig4} (a) of the main text. Hence these simulated curves do not quantitatively replicate experimental results. 

Nevertheless, the symmetry between the heating and cooling branches is well-preserved. The data also reveal a phase-interchange behavior. These results demonstrate how incorporating even basic spatial correlations can qualitatively alter the effective transport behavior of a composite medium and explain the unexpected hysteresis observed in McLachlan's experiments \cite{McLachlan1988, fn_McLachlan}. 

We note that  Mendelson \cite{Mendelson1997} had already discovered in the corresponding bond percolation problem on the square lattice (as opposed to the conductivity of a resistor network that is studied here) that such correlated placement of bonds systematically shifts the percolation threshold away from $p_c=0.5$ and also results in Sykes-Essam matching lattices  \cite{Mendelson1997}. 
\end{appendix}
\onecolumngrid
\begin{center}
    $\ast\ \ast\ \ast\ \ast\ \ast\ \ast\ \ast\ \ast$
\end{center}

\clearpage
\setcounter{section}{0}
\setcounter{figure}{0}
\renewcommand{\thefigure}{S\arabic{figure}}
\setcounter{equation}{0}
\renewcommand{\theequation}{S\arabic{equation}}
\renewcommand{\thetable}{S\arabic{table}}
\onecolumngrid
 \section*{\underline{Supplemental Material}}
 \vspace{1em}
     \small{This Supplemental Material provides the details of sample preparation and characterizations. We describe the resistor network simulation used in the main text, and give additional supporting data. We also give (i) a concise background on the generalized effective medium theory, (ii) the derivation of the electrical duality relation applied to an isotropic two-phase medium, and (iii) the analogy between the magnetic transition and conductivity percolation so that somewhat disparate ideas are put together in one place in the notation of the Letter.}
\vspace{1em}
\twocolumngrid
\resumetoc
\tableofcontents
\section{Sample details}
 \begin{figure}[h]
    \centering
    \includegraphics[width=0.48\textwidth]{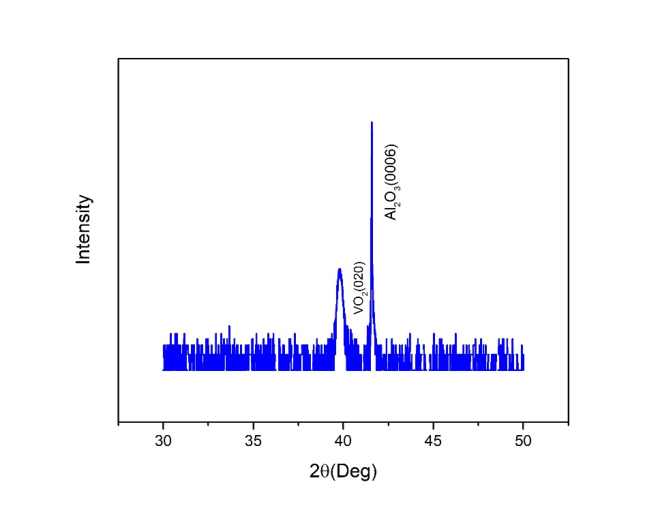}
    \caption{XRD pattern showing VO$_2$($020$) reflection and the Al$_2$O$_3$($0006$) substrate peak. The sharp VO$_2$($020$) peak, located near 2$\theta\approx39.9^{\circ}$, indicates a preferential out-of-plane orientation of the VO$_2$ thin film. }
    \label{Fig1_Supp}
\end{figure}
 \begin{figure}[h]
    \centering
    \includegraphics[width=0.48\textwidth]{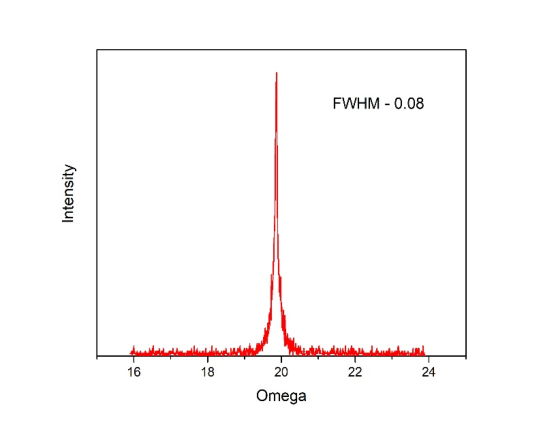}
    \caption{Omega scan around VO$_2$($020$) reflection showing a full width at half maxima(FWHM) of $\sim0.08^{\circ}$, indicative of high crystallinity and good structural quality of the thin film.}
    \label{Fig2_Supp}
\end{figure}
 \begin{figure}[!h]
    \centering
    \includegraphics[width=0.48\textwidth]{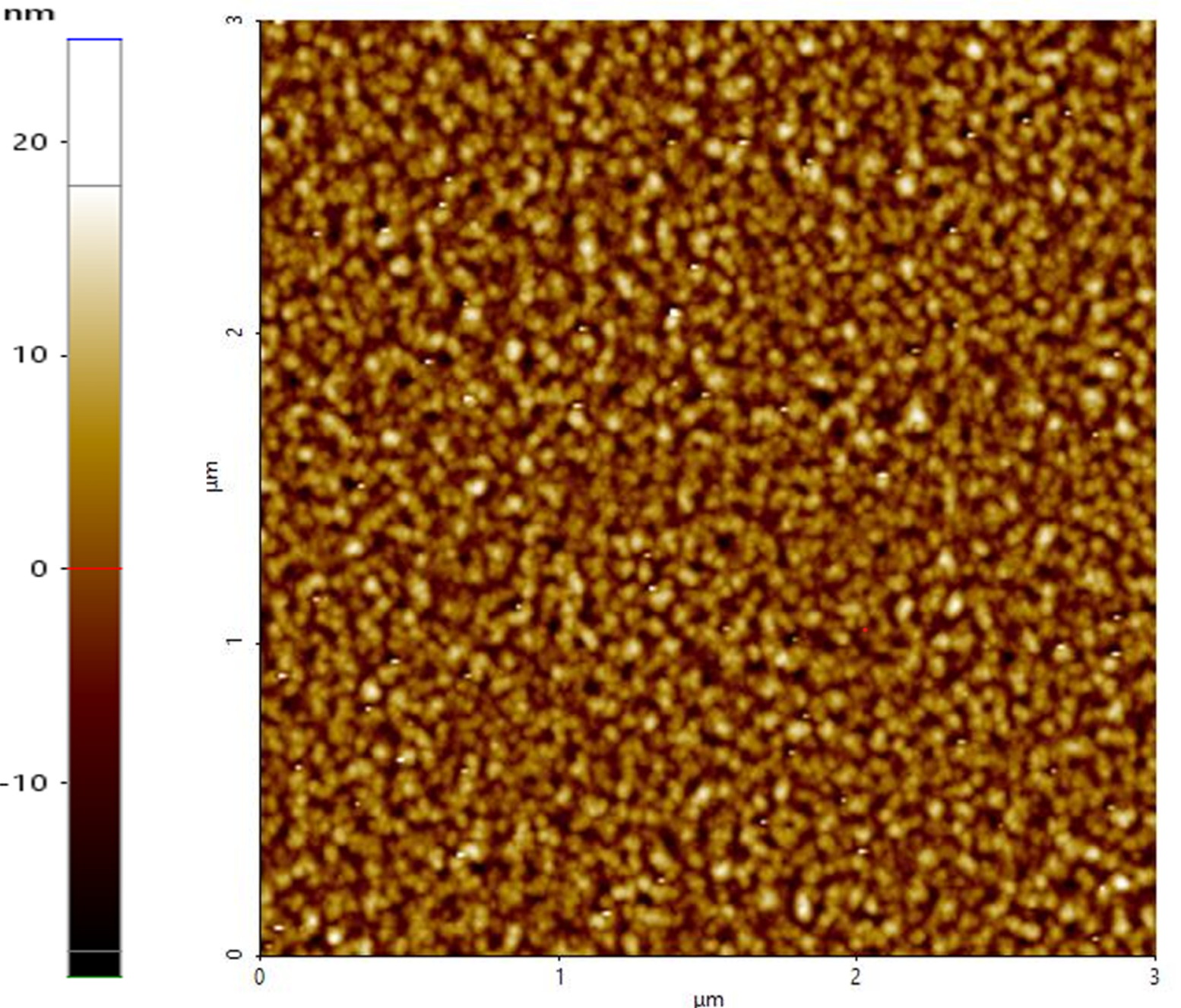}
    \caption{AFM image showing the surface morphology of the VO$_2$ thin film over a scan area of ($3\times3$ $\mu$m$^2$). The root mean square roughness is approximately $4$ nm, implying a relatively smooth surface of the grown thin film.}
    \label{Fig3_Supp}
\end{figure}
Epitaxial thin films of VO$_2$ were deposited on sapphire ($0001$) single crystal substrates ($10$ mm $\times$ $10$ mm $\times$ $0.5$ mm in size) using pulsed laser deposition with a $248$ nm excimer laser. The surface of the substrates was solvent-cleaned with acetone and IPA. The V$_2$O$_5$ target was pre-sputtered with $1500$ pulses right before deposition. The PLD depositions were carried out at an oxygen partial pressure of $10^{-2}$  mbar while the substrates were maintained at a temperature of $600$ $^{\circ}$C. The laser energy density was kept at $1.2$ J/cm$^{2}$ with a repetition rate of $3$ Hz and a pulse duration of $20$ ns. The distance between the target and substrate was about $60$ mm. After the deposition, the VO$_2$ samples were cooled to room temperature at a rate of $3$ $^{\circ}$C/min at the same oxygen partial pressure as during growth. The thickness of the as-deposited films is about $40$ nm. 

XRD analysis was used to confirm the phase. As can be seen in Fig. \ref{Fig1_Supp} the dominant sapphire peak is indexed as Al$_2$O$_3$($0006$) while the additional peak to the left is of monoclinic VO$_2$($020$) observed at $2\theta\approx 39.9^{\circ}$. An omega scan around the VO$_2$($020$) peak reveals a FWHM of $\sim0.08^{\circ}$ indicating a good structural quality and a high degree of crystallinity of the grown thin film [Fig. \ref{Fig2_Supp}]. Surface morphology of the VO$_2$ thin film was characterized using AFM over a scan area of $3\times3$ $\mu$m$^2$ [Fig. \ref{Fig3_Supp}]. The surface was found to be relatively smooth, exhibiting a root mean square roughness of approximately $4$ nm.

\section{Effective Medium Theory}
Effective medium theories (EMT) provide theoretical framework to determine the macroscopic properties of composite materials consisting of different phases \cite{Landauer1978, Choy_Book, Choi1996, Zhen2022, Jose_PRB2018, Hilton_PRL2007}. These model a composite material as a homogeneous medium with effective macroscopic properties that depend on the characteristics and distribution of the constituent phases. 

The Maxwell-Garnett mixing formula \cite{Choy_Book}
\begin{equation}
    \frac{\sigma-\sigma_h}{\sigma + 2\sigma_h}=\delta_i \frac{\sigma_i - \sigma_h}{\sigma_i + 2\sigma_h}
\end{equation}
is one of the earliest effective medium theory. It describes the effective conductivity $\sigma$ of a binary composite material where small spherical inclusions ($\sigma_i$) are dispersed with volume fraction $\delta_i$ in a host medium ($\sigma_h$). Later, Bruggeman extended the theory to systems with higher inclusion concentration and considered the inclusion and the host on a completely symmetrical basis \cite{Landauer1978}. In $d$ dimensions for a two-phase medium with constituent conductivities $\sigma_M$ (conductor) and $\sigma_I$ (non-conductor) the Bruggeman's symmetrical approximation yields \cite{Rozen_APL2006, Koughia_JVSTA, Stroud1975}
\begin{equation}
(1-p)\frac{\sigma_I - \sigma}{\sigma_I + (d-1)\sigma}
+ p \frac{\sigma_M - \sigma}{\sigma_M + (d-1) \sigma} = 0,
\end{equation}
where $\sigma$ is the effective conductivity and $p$ represents the conductor volume fraction.
Further, the effective medium approximation predicts that for a network the effective conductivity ($\sigma_E$) is the solution of the following equation \cite{Kirkpatrick1971},
\begin{equation}
    \int_{0}^{\infty}\frac{\sigma-\sigma_E}{\sigma+(Z/2-1)\sigma_E}\psi(\sigma)d\sigma=0.
\end{equation}
Here, $\psi(\sigma)$ represents the distribution function of conductivity $\sigma$, and $Z$ is the coordination number.

Although the later versions of the EMT predict a nontrivial percolation threshold (i.e., in between 0 and 1), but EMT cannot reproduce the correct power law of percolation near the percolation threshold \cite{Sahimi_book2023}. Moreover, the percolation theory is applicable only near the metal-insulator transition region when the ratio of conductivities $\sigma_I/\sigma_M \approx 0$, whereas effective medium theories can be applied to the entire range of conductor volume fraction with a definite value of the conductivity ratio.

To address these limitations McLachlan proposed the following generalized effective medium theory formula which provides a unified framework by combining aspects of both percolation and standard effective medium theory \cite{McLachlan1990}
\begin{equation}\label{Eqn:GEM}
(1-p)\frac{\sigma_I^{1/t}-\sigma^{1/t}}{\sigma_I^{1/t}+C\sigma^{1/t}}+p\frac{\sigma_M^{1/t}-\sigma^{1/t}}{\sigma_M^{1/t}+C\sigma^{1/t}}=0.
\end{equation}
Here $p$ is the conductor volume fraction. $C=\frac{1-p_c}{p_c}$, with $p_c$ being the percolation threshold, $t$ is the critical exponent, and $\sigma_I$ and $\sigma_M$ are conductivities of the pure insulating and conducting phases respectively. Dividing each conductivity by $\sigma_M^{1/t}$ yields Eq. 1 of the main text. We used Eq. \ref{Eqn:GEM} to fit the data in Fig. 1 (c--e). We set $t=2.25$ as the only global fitting parameter across all the fits. Uncorrelated random resistors fit with $t=1.08$ and $p_c=0.5$. We emphasize that these parameters, $t$ in particular, should be treated only as fitting parameters since the Eq. \ref{Eqn:GEM} is essentially an empirical equation.

\section{Resistance Network Simulations}
In order to calculate conductivity under a steady state, one can use the Ohm's law and the continuity equation 
\begin{equation}\label{Eqn:Continuity}
\begin{aligned} 
\vec{j}(\vec{r}) = \sigma(\vec{r})\vec{E}(\vec{r})&=-\sigma(\vec{r}) \vec{\nabla} V(\vec{r}), \\
\vec{\nabla} \cdot \vec{j}(\vec{r})&=0
\end{aligned}
\end{equation}
for the local voltage $V(\vec{r})$ and the current density $\vec{j}(\vec{r}).$ These equations can be solved to any desired accuracy by using finite difference approximation \cite{Kirkpatrick_RMP,Webman-Jortner-Cohen}. By introducing a regular square mesh of points ${\vec{r_i}}$ with separation $\Delta r$ one obtains a system of linear equations
\begin{equation}\label{Eqn:mesh}
    \sum_{j} g_{ij}(V_i - V_j)=0,
\end{equation}
where $V_i$ is the voltage at $\vec{r}=\vec{r_i},$ and
\begin{equation}
    g_{ij} = \sigma[(\vec{r_i}+\vec{r_j})/2].
\end{equation}
Here $i$ and $j$ are neighboring sites on the mesh. Eq. \ref{Eqn:mesh} holds for all the points $\vec{r_i}$ not at the surface. Kirkpatrick \cite{Kirkpatrick1971} has noted that Eq. \ref{Eqn:mesh} is identical to Kirchhoff's current law for a regular network of random-valued conductance $g_{ij}$, with $V_i$ representing the voltage at the $i^{th}$ node. The resistor-network on a lattice thus provides a model for a continuous medium with position dependent conductivity. 

\subsection*{Simulation for random uncorrelated (Bernoulli) network}
\begin{figure}[!h]
    \centering
    \includegraphics[width=0.38\textwidth]{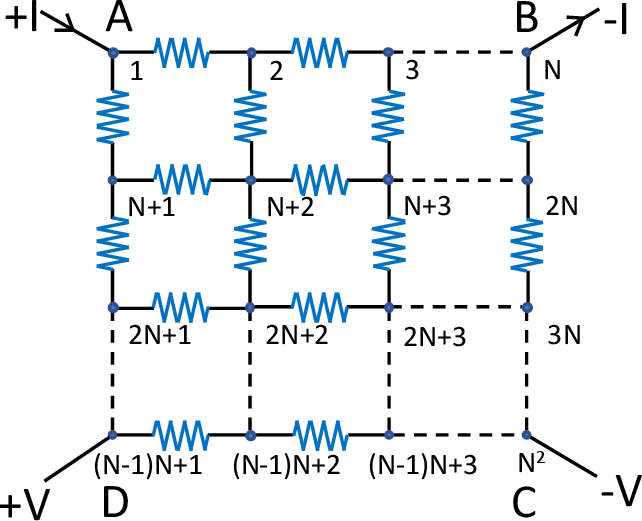}
    \caption{Schematic of an $N\times N$ square resistor network. Current is injected at node {\sf A} and extracted at the adjacent node {\sf B}, while the voltage is measured between the remaining two corners {\sf D} and {\sf C} to determine the four-probe resistance of the network.}
    \label{Fig4_Supp}
\end{figure}

To simulate the conductivity of VO$_2$ thin film we first considered a $2$D square resistor network with a (spatially uncorrelated) binary distribution of conductivities $\sigma_1$ and $\sigma_2$ occurring with probabilities $p$ and $1-p$, respectively \cite{Kirkpatrick1971}. 
But our simulation was a little different than usual method; usually one has two equipotential leads running along the two edges and fully covering them. We did the simulation in a four-contact geometry (Fig. \ref{Fig4_Supp}) keeping similarity with the experiment. Furthermore, in the spirit of Van der Pauw \cite{vanderPauw}, the inferred resistance in each configuration was determined by averaging the resistances determined from adjacent pairs. 

For this modified geometry we can rewrite the Kirchhoff's current law as
\begin{equation}\label{Eqn:Kirchoff}
    \sum_{j} g_{ij}(V_i - V_j) = \left\{ \begin{array}{cc}
         +I, & \text{source node}  \\
         -I, & \text{sink node}\\
         0,  & \text{otherwise}
    \end{array}\right.
\end{equation}
Eq. \ref{Eqn:Kirchoff} applies to every node in the network. We adopt the convention that the incoming current is positive, while outgoing current is negative. For a lattice of size $N \times N$, this yields a system of N$^2$ linear equations. By specifying an input current, the solution of this system of equations provides the voltage at each node. The set of equations can be expressed in matrix form as
\begin{equation} \label{Eqn:Kirchoff_matrix}
    G \cdot
    \begin{pmatrix}
        V_1 \\
        V_2 \\
        \vdots \\
        V_N \\
        \vdots \\
        V_{N^2}
    \end{pmatrix}=
    \begin{pmatrix}
        I \\
        0 \\
        \vdots \\
        -I \\
        \vdots \\
         0
    \end{pmatrix}.
\end{equation}
$G$ is the conductance matrix, given by
\begin{equation}
G_{ij} =
\begin{cases}
\displaystyle\sum_{k \in \mathcal{N}(i)} g_{ik}, & \text{if } i = j \\
- g_{ij}, & \text{if } j \in \mathcal{N}(i) \\
0, & \text{otherwise}
\end{cases},
\end{equation}
where $\mathcal{N}(i)$ is the set of nearest neighbors of node $i$.
Since G is singular we fixed the potential of node $N^2$ to zero, and solved the remaining ($N^2-1$) linear equations directly using MATLAB's sparse linear solver. For a given network configuration, a current I is applied between nodes {\sf A} and {\sf B} (Fig. \ref{Fig4_Supp}) and Eq. \ref{Eqn:Kirchoff_matrix} is solved to obtain the node voltages $V_i$. The four-probe resistance is then calculated as $R_{{\sf DC}}=(V_{\sf D} - V_{\sf C})/I.$
Next the four corner nodes are rotated by $90^\circ$ counter-clockwise, making {\sf D} and {\sf A} the current source and sink, respectively. Resistance is then calculated as $R_{{\sf CB}} = (V_{\sf C} - V_{\sf B})/I$. The final resistance $R$ for that random resistor network is taken to be the average of $R_{{\sf DC}}$ and $R_{{\sf CB}}$, viz., 
$R=(R_{\sf CB}+R_{\sf DC})/2.$ The conductivity is then simply determined by taking inverse of the two dimensional resistance. 

 \begin{figure}[!h]
    \centering
    \includegraphics[width=0.38\textwidth]{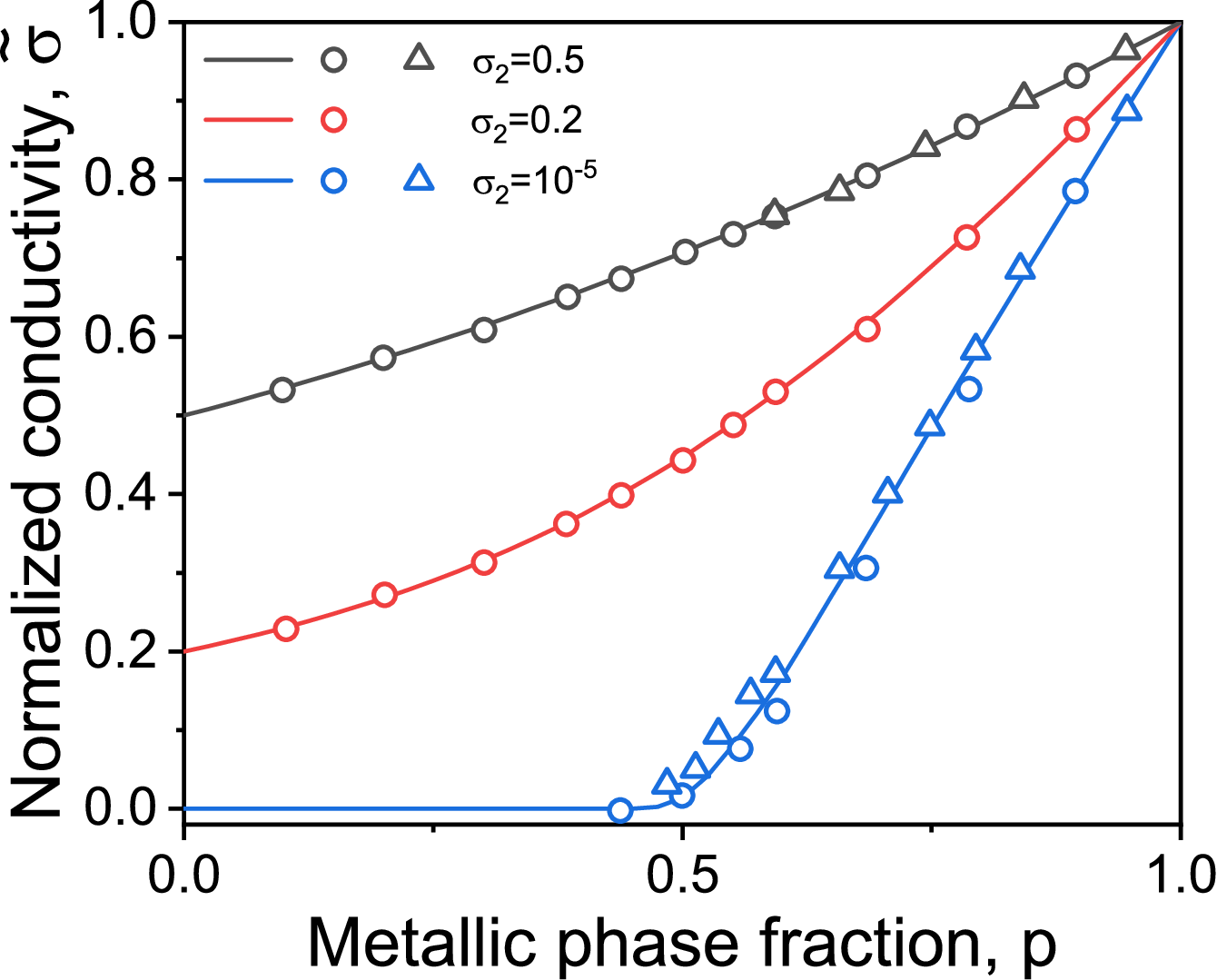}
    \caption{Conductivity of a two-dimensional $40 \times 40$ square lattice network with bond conductivities $\sigma_1$ and $\sigma_2$ randomly assigned with probabilities $p$ and $1-p$ respectively. Here, $\sigma_1=1$ (fixed for all three datasets) and $\sigma_2=0.5, 0.2, 10^{-5}$. The results obtained from our method of simulation (solid lines) fully match with those reported in Ref. \onlinecite{Kirkpatrick1971} (symbols).}
    \label{Fig5_Supp}
\end{figure}

Although our method of simulation is a little different than the conventional one, unsurprisingly, the resulting conductivities show excellent agreement (see Fig. \ref{Fig5_Supp}) with previously reported data in Ref \cite{Kirkpatrick1971}. Figure \ref{Fig5_Supp} presents the normalized conductivity as a function of metallic phase fraction $p$ for a $40 \times 40$ square network. In the network a fraction $p$ of the bonds are metallic with conductivity $\sigma_1$ and the remaining fraction $1-p$ of the bonds are insulating with conductivity $\sigma_2<\sigma_1$, randomly distributed across the network. In all the three datasets $\sigma_1$ is fixed at $1$ while $\sigma_2$ takes values of $0.5$, $0.2$, and $10^{-5}$. The solid lines are our results while the symbols corresponds to the data from Ref. \cite{Kirkpatrick1971}.

The results of the simulation are shown in Fig 4(a) [Main manuscript] where they are superposed on the experimental data to highlight the mismatch for all values of $p$, except around $p=0.5$.
\subsection*{Correlated network--Supplementary data}
As mentioned in the main text, match with the experimental data is achieved by brute-force trial and error. To simulate the complete evolution during heating (cooling) we begin with a fully insulating (metallic) phase where all the resistors in the grid of size $40 \times 40$ are insulators (metals). Circular metallic (insulating) patches of radius $1.5$ are then added sequentially at random position (See End Matter of the Letter). After each addition the network resistance is calculated and compared with the corresponding experimental value. If the computed resistance deviates by more than $5\%$, the configuration is discarded and a new patch is attempted. This process continues until the simulated resistance falls on the experimental curve (within 3-5\%), thereby generating a plausible microstructure consistent with the macroscopic behavior. 

\begin{figure}[!t]
    \centering
    \includegraphics[width=0.38\textwidth]{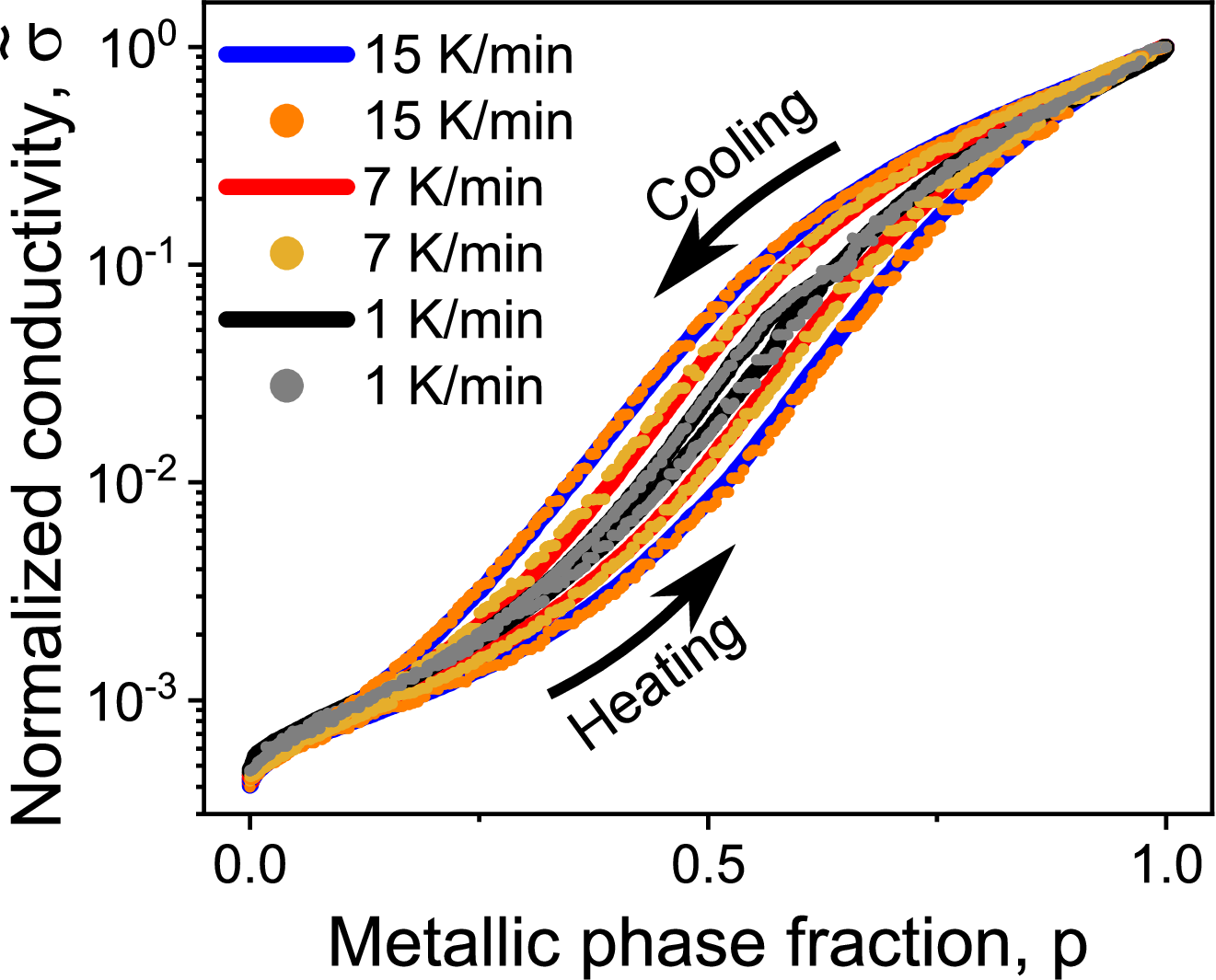}
    \caption{Simulations are made to match with the experimental data by brute-force trial and error for different temperature sweep rates: $1$ K/min, $7$ K/min, and $15$ K/min. The solid lines are experimental data and dots represent the simulated results.}
    \label{Fig6_Supp}
\end{figure}

Results of the simulation for the temperature sweep rate of 1K/min are already shown in Fig 4 (b,c) [main text]. Figure \ref{Fig6_Supp} shows simulations made to match the experimental data corresponding to different temperature sweep rates ($1$ K/min, $7$ K/min, and $15$ K/min). For each sweep rate, the heating and cooling curves are simulated for multiple times since the same effective conductivity can correspond to a large number of different microscopic configurations. Here the result of one of these simulation runs is superposed on the experimental data. 

\begin{figure}[t]
    \centering
    \includegraphics[width=0.48\textwidth]{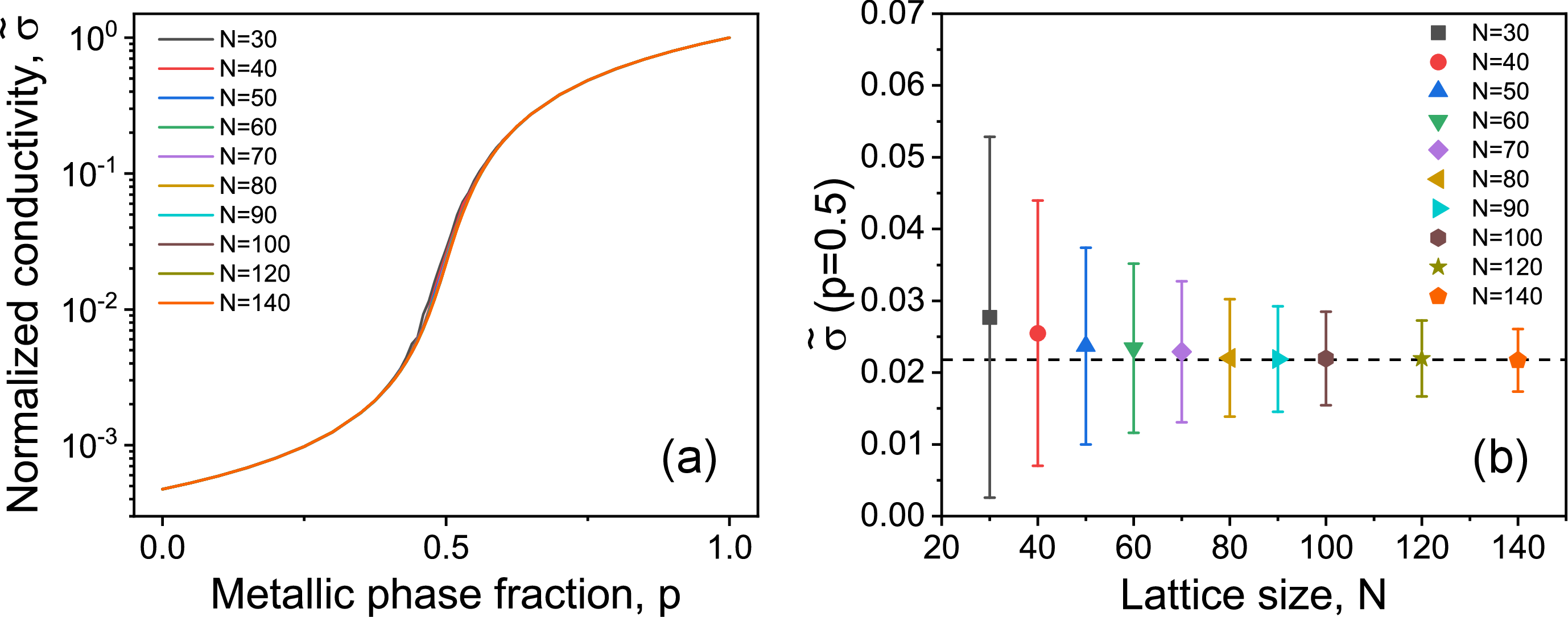}
    \caption{{\it Finite-size effect in simulation}.---(a) Four-probe conductivity calculated with conductivity ratio $\sigma_2/\sigma_1 = 4.7\times10^{-4}$ for different lattice sizes $N^2$, N=30, 40, 50, 60, 70, 80, 90, 100, 120, 140. (b) Normalized conductivity at metallic phase fraction $0.5$ approaches the geometric mean (dashed line) of $\sigma_1$ and $\sigma_2$ as the network size increases. The error bar is calculated over $10^3$ simulation runs for each lattice size $N$.}
    \label{Fig7_Supp}
\end{figure}

As these nucleation pathways correspond to extremely rare configurations, most of the simulation runs hit a dead end before evolving through the entire transition. Thus, we have considered only $40\times40$ lattice to keep computation time manageable. Although the size like this is quite small to account the finite size effect, we want to point out that in Fig. \ref{Fig7_Supp} normalized conductivities (Bernoulli) for different lattice sizes, $N=30, 40, 50, 60, 70, 80, 90, 100, 120, \text{and } 140$ are practically overlapping with each other. Thus in respect of the calculated conductivity value the lattice size greater than $40$ makes no significant difference. Furthermore, we believe that our averaging of the conductivity of the simulated composite network measured in two orthogonal directions for each configuration has partially offset the finite size effects and aided isotropy.

\begin{figure}[t]
    \centering
    \includegraphics[width=0.48\textwidth]{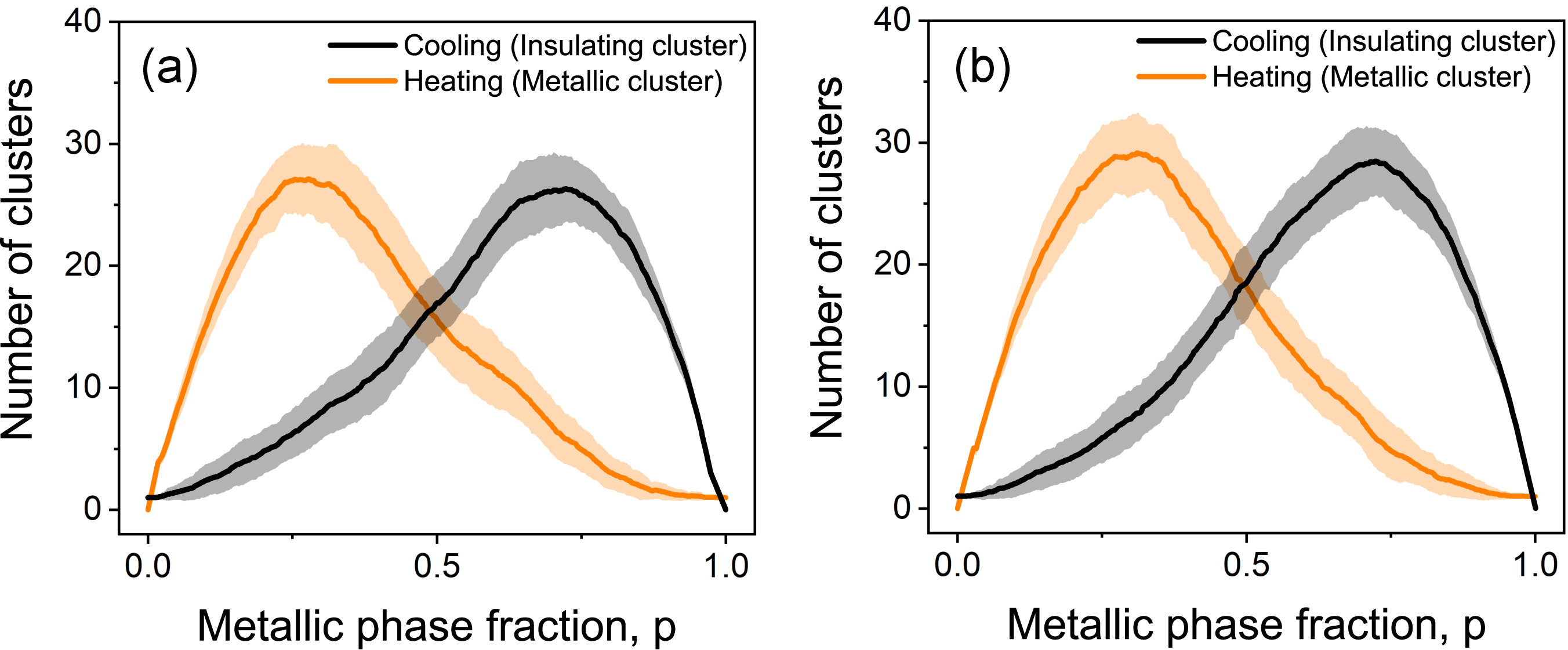}
    \caption{$p$ dependence of mean number of insulating and metallic clusters  during cooling and heating for temperature sweep rates (a) $7$ K/min and (b) $15$ K/min. The shaded region represents the standard deviation.}
    \label{Fig8_Supp}
\end{figure}

Figure \ref{Fig8_Supp} presents the evolution of the mean number of clusters--insulating during cooling (black) and metallic during heating (orange) as a function of the metallic phase fraction, $p$, for two different ramp rates: (a) $7$ K/min and (b) $15$ K/min. The data corresponding to the 1K/min sweep rate are already shown in Fig. 4 (c) [main text]. A metallic (insulating) cluster is defined by one or more than one connected metallic (insulating) resistors surrounded by insulating (metallic) resistors. We have used MATLAB function \texttt{bwlabel} to obtain the connectedness of resistors in a specific phase from a binary image of the corresponding resistor grid \cite{Haralick_Book}. The number of clusters exhibits a characteristic non-monotonic behavior, peaking at an intermediate phase fractions \cite{Lin2022}. This behavior reflects a transition pathway proceeding through the formation of many small disconnected domains which later merge into a percolating network. The shaded regions represent the standard deviation across $61$ (heating) and $70$ (cooling) distinct simulation runs for $7$ K/min and $46$ (heating) and $67$ (cooling) for $15$ K/min ramp rates. Also note, as discussed in the main text for $1$ K/min ramp rate, the mean number of clusters during heating (metallic) and cooling (insulating) at $7$ and $15$ K/min ramp rates qualitatively show the phase-reversal symmetry in the domain dynamics associated with the forward and reverse paths of the transition.

 \begin{figure}[t]
    \centering
    \includegraphics[width=0.48\textwidth]{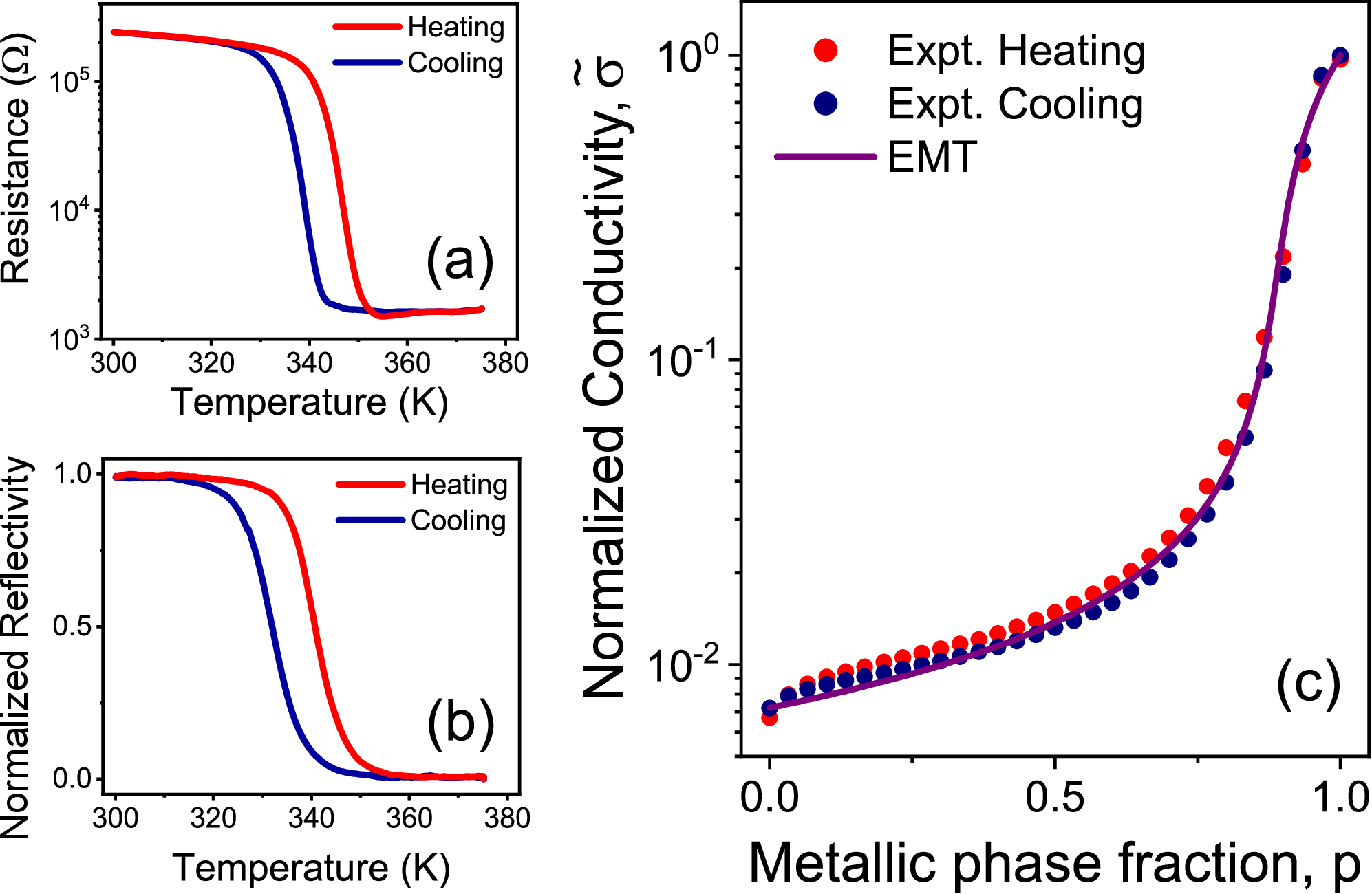}
    \caption{Metal to insulator transition in a thicker ($\sim100 \text{ nm}$) VO$_2$ film with temperature sweep rate $2$ K/min, monitored via the simultaneous measurement of (a) resistance and (b) reflectivity. (c) Normalized conductivity $\tilde{\sigma}(p,h)$ is shown with the dots and solid line is the fit using generalized effective medium theory. Fitting parameters are $t=0.78$ and $p_c=0.8875$. Compare data with Ref. \onlinecite{Rozen_APL2006}.}
    \label{Fig9_Supp}
\end{figure}

\section{Absence of phase-inversion duality in a thicker VO$_2$ film}
Figure \ref{Fig9_Supp} (a-b) show simultaneous measurements of resistance and reflectivity on a thicker ($\sim 100$ nm) VO$_2$ film with temperature ramp rate $2$ K/min. The normalized conductivities for heating and cooling branch are plotted as a function of metallic phase fraction with the same procedure as discussed in the main text i.e., eliminating the common variable (temperature) from the resistance and reflectivity data[Fig. \ref{Fig9_Supp} (c)]. Note that the behavior of normalized conductivity is quite different than the $2$D data. Nevertheless, the data fit well with the generalized effective medium theory with parameters $t=0.78$ and $p_c=0.8875$. 

\section{Duality and phase interchange symmetry--Background Theory}  
In this section we derive electrical duality \cite{Keller, Dykhne, Mendelson_75} for a two-dimensional material and show how it relates to the phase-interchange symmetry for a statistically  homogeneous and isotropic two-phase disordered material. The material described closely follows Ref. \onlinecite{Torquato}. 
\subsection{Duality of the electrical conductivity}
Consider an electrically conducting medium in two dimensions obeying Ohm's law locally, $$ \vec{j}(\vec{x}) = \sigma (\vec{x})\vec{E}(\vec{x}) .$$ The continuum microscopic versions of the Kirchhoff circuit laws for charge and energy conservation are
\begin{equation}\label{solenoid-irrotation}
 \vec{\nabla} \cdot \vec{j}(\vec{x}) = 0,\; \textrm{and}\;  \vec{\nabla} \times \vec{E} (\vec{x})= 0. 
 \end{equation}
 The notion of electric duality rests on the equivalence in {\em two dimensions} of the divergence operation and the combined operation of a curl followed by a $90^o$ rotation. We define two-dimensional dual vectors $\vec{j}^*(\vec{x})$ and $\vec{E}^*(\vec{x})$ as 
\begin{equation}\label{def_dualj}
\vec{j}^* (\vec{x})= \Lambda \mathbb{R}_\perp \vec{E} (\vec{x})
\end{equation}
and
\begin{equation}\label{def_dualE}
\vec{E}^*(\vec{x}) = \Lambda^{-1} \mathbb{R}_\perp \vec{j} (\vec{x})\quad.
\end{equation}
Here $\Lambda$ is an arbitrary constant with units of conductivity and 
\[ \mathbb{R}_\perp = \begin{pmatrix} 0 & 1 \\ -1 & 0 \end{pmatrix}\]
is a two dimensional rotation matrix effecting a perpendicular rotation.

Now
\[
\vec{\nabla} \cdot \vec{j}^* (\vec{x})= \vec{\nabla} \cdot [\Lambda \mathbb{R}_\perp \vec{E}(\vec{x})]= \Lambda(\partial_x \ \partial_y) \begin{pmatrix} 0 & 1 \\ -1 & 0 \end{pmatrix} \begin{pmatrix} E_x \\ E_y \end{pmatrix}
\]
\[
= \Lambda (\partial_x \ \partial_y) \begin{pmatrix} E_y \\ -E_x \end{pmatrix}  = \Lambda [\vec{\nabla} \times \vec{E}(\vec{x})] = 0
\]
Similarly,
\[
\vec{\nabla} \times \vec{E}^*(\vec{x}) = \Lambda^{-1}(-\partial_y,  
\partial_x) \begin{pmatrix} 0 & 1 \\ -1 & 0 \end{pmatrix} \begin{pmatrix} j_x \\ j_y \end{pmatrix} 
\]
\[
= \Lambda^{-1}(-\partial_y, \partial_x) \begin{pmatrix} j_y \\ -j_x \end{pmatrix} 
= -\Lambda^{-1}[\vec{\nabla} \cdot \vec{j}(\vec{x})]  = 0
\]
Thus, given Eq. \ref{solenoid-irrotation},  $\vec{j}^*(\vec{x})$ is also solenoidal and $\vec{E}^*(\vec{x})$ is also irrotational, forming a different conductivity problem.
If we define
\[ \vec{j}^*(\vec{x}) = \sigma^* (\vec{x})\vec{E}^*(\vec{x}), \]
then
\[
\Lambda \mathbb{R}_\perp \vec{E}(\vec{x}) = \sigma^*(\vec{x}) \Lambda^{-1} \mathbb{R}_\perp \vec{j}(\vec{x}).
\]
Using the fact that $ \vec{j}(\vec{x}) = \sigma(\vec{x})\cdot \vec{E}(\vec{x})$, we obtain
\[
\sigma(\vec{x}) = \left[ \sigma^*(\vec{x}) \Lambda^{-1} \mathbb{R}_\perp \right]^{-1} \Lambda \mathbb{R}_\perp
\]
Thus
\begin{equation}\label{micro_dual_sigma}
 \sigma^*(\vec{x})=\Lambda^2 \mathbb{R}_\perp [\sigma(\vec{x})]^{-1} \mathbb{R}_\perp^{-1}
\end{equation}
Let the effective conductivities of these two different conductivity problems be given by the corresponding averaged relations
\[\langle \vec{j}(\vec{x})\rangle=\sigma_e(\sigma(\vec{x})) \langle \vec{E}(\vec{x}) \rangle, \]
\[\langle \vec{j}^*(\vec{x})\rangle=\sigma_e(\sigma^*(\vec{x})) \langle \vec{E}^*(\vec{x}) \rangle .\]
We note that  $\sigma_e (\sigma(\vec{x}))$ and $\sigma_e (\sigma^*(\vec{x}))$ denote numbers resulting from the averaging over microscopic configurations corresponding to the local conductivities $\sigma(\vec{x})$ and $\sigma^*(\vec{x})$ in the original and the dual media, respectively. It is emphasized that the effective conductivity function $\sigma_e(...)$ is the same for either problem. 
Averaging Eqs.\ref{def_dualj} and \ref{def_dualE} gives
\[\langle \vec{j}^*(\vec{x})\rangle = \Lambda \mathbb{R}_\perp \langle \vec{E}(\vec{x})\rangle\] 
\[\langle \vec{E}^*(\vec{x})\rangle = \Lambda^{-1} \mathbb{R}_\perp \langle \vec{j}(\vec{x})\rangle\]
Thus
\[\langle \vec{E}^*(\vec{x})\rangle = \Lambda^{-1} \mathbb{R}_\perp \sigma_e(\sigma(\vec{x})) \langle\vec{E}(\vec{x})\rangle\]
\[\hspace{2cm}= \Lambda^{-2} \mathbb{R}_\perp \sigma_e(\sigma(\vec{x})) \mathbb{R}_\perp^{-1} \langle\vec{j}^*(\vec{x})\rangle.\]
Hence we have
\[\sigma_e(\sigma^*(\vec{x}))=\Lambda^2 [\mathbb{R}_\perp \sigma_e (\sigma(\vec{x}))\mathbb{R}_\perp^{-1}]^{-1}=\Lambda^2 [\mathbb{R}_\perp \sigma_e^{-1}(\sigma(\vec{x})) \mathbb{R}_\perp^{-1}]\]
Or
\begin{equation}\label{duality_relation}
    \mathbb{R}_\perp \sigma_e(\sigma(\vec{x}))\mathbb{R}_\perp^{-1}\sigma_e(\sigma^*(\vec{x}))=\Lambda^2 \mathbb{I}.
\end{equation}
This is the well known {\em duality relation} \cite{Torquato}.

\subsection{Phase-interchange relationship for isotropic two-phase media}
Now if we consider $\sigma(\vec{x})$ to be isotropic then for a composite with two phases having scalar conductivities $\sigma_1$ and $\sigma_2$ then we have
\[
\sigma(\vec{x}) = \begin{cases} \sigma_1\mathbb{I} & \text{when} \ \vec{x} \in \text{Region 1} \\ \sigma_2\mathbb{I} & \text{when} \ \vec{x} \in \text{Region 2} \end{cases}
\]
where Region 1 has a fraction \( p \).
From now on we use the notation, $\sigma_e(\sigma(\vec{x}))=\sigma_e(p,\sigma_1,\sigma_2)$.

\noindent From Eq. \ref{micro_dual_sigma}
\[
\sigma^*(\vec{x}) = \begin{cases} \Lambda^2/\sigma_1\mathbb{I} & \text{when} \ \vec{x} \in \text{Region 1} \\ \Lambda^2/\sigma_2\mathbb{I} & \text{when} \ \vec{x} \in \text{Region 2} \end{cases}
\]
In the discussion so far $\Lambda^2$ has not been specified beyond its units. Let us choose \( \Lambda^2 = \sigma_1 \sigma_2 \). Then
\[
\sigma^*(\vec{x}) = \begin{cases} \sigma_2\mathbb{I} & \text{when} \ \vec{x} \in \text{Region 1} \\ \sigma_1\mathbb{I} & \text{when} \ \vec{x} \in \text{Region 2} \end{cases} \ .
\]
Thus the local conductivities of the dual material are just the {\em phase-interchanged} conductivities of the original material.
Then the duality relation of Eq. \ref{duality_relation} becomes
\begin{equation}\label{duality_relation_microisotropic}
\mathbb{R}_\perp \sigma_e(p,\sigma_1,\sigma_2)\mathbb{R}_\perp^{-1} \sigma_e(p,\sigma_2,\sigma_1)=\sigma_1\sigma_2\mathbb{I},
\end{equation}
where $\sigma_e(p,\sigma_1,\sigma_2)$ and $\sigma_e(p,\sigma_2,\sigma_1)$ denote the effective conductivities of the original and phase-interchanged materials respectively. 

Further, if we assume the composite is macroscopically isotropic then $\sigma_e$ becomes rotationally-invariant. Then the duality relation [Eq. \ref{duality_relation_microisotropic}] reduces to
\begin{equation}\label{duality_relation_macroisotropic}
\sigma_e(p,\sigma_1,\sigma_2)\sigma_e(p,\sigma_2,\sigma_1)=\sigma_1\sigma_2.
\end{equation}
Rearranging, we obtain
\begin{equation}
\sigma_e(p,\sigma_1,\sigma_2)\sigma_e(1-p,\sigma_1,\sigma_2)=\sigma_1\sigma_2.
\end{equation}
Let $h=\sigma_2/\sigma_1$.

Since the conductivity is a homogeneous function of degree 1,
\[
\sigma(p, \sigma_1, \sigma_2) = \sigma_1 \tilde{\sigma}(p,h), \ \text{and}\ \sigma(1-p, \sigma_1, \sigma_2) = \sigma_1 \tilde{\sigma}(1-p,h).
\]
Thus
\[
\tilde{\sigma}(p,h) \,\tilde{\sigma}(1-p,h) = h,
\]
viz., the product of the normalized conductivity of the random two-phase isotropic medium and its phase-interchanged counterpart is a constant \( h \) [Keller-Dykhne-Mendelson relationship].

\section{Analogy with magnetic critical phenomena: Scaling and data collapse}
The well-known scaling hypothesis for the critical magnetic phase transitions, that is justified by the renormalization group framework, postulates that near the critical temperature $T_c$ the singular part of any free energy, say Gibbs' $G_s(\tau,H)$, can be described by the generalized homogeneous function of the reduced temperature $\tau=(T-T_c/)T_c$ and external magnetic field $H$ \cite{Stanley_RMP}. This implies that there exist two numbers $a_H$ and $a_T$, the field and temperature scaling powers respectively, such that for all positive $\lambda$, the singular part $G_s(\tau,H)$, at the phase transition  is a generalized homogeneous function and obeys the  equation
\begin{equation}\label{Scaling_GibbsPotential}
G_s(\lambda^{a_T}\tau,\lambda^{a_H}H)=\lambda G_s(\tau,H).
\end{equation}
Differentiating Eq. \ref{Scaling_GibbsPotential}, the magnetization $M(\tau,H)$ near the critical point is given by
\begin{equation}\label{Scaling_magnetization}
    M(\lambda^{a_T}\tau,\lambda^{a_H}H)=\lambda^{1-a_H}M(\tau,H).
\end{equation}
Since Eq. \ref{Scaling_magnetization} is valid for all positive $\lambda$, with the choice $\lambda=H^{-1/a_H}$ 
\begin{equation}\label{Scaling_function_eqn_mag}
    M(\tau,H)=H^{1/\delta}\phi(\tau/H^{1/\beta\delta}).
\end{equation}
where $1/\delta=(1-a_H)/a_H$ and $ 1/\beta\delta = a_T/a_H$.
The scaling function $\phi(\tau/H^{1/\beta\delta})$ has the following limits:
\begin{equation}
    \phi(y)=\begin{cases}
        \text{const.}, \quad y\rightarrow 0\\
        |y|^\beta, \quad y\rightarrow -\infty
    \end{cases}.
\end{equation}
 With this asymptotic form of $\phi(y)$ Eq. \ref{Scaling_function_eqn_mag} reproduces the power-law behavior of the magnetization around the transition point:
\begin{equation}\label{magnetization_limits}
\begin{aligned}
\begin{split}
     &M(0,H) \sim H^{1/\delta},  \\
     &M(\tau,0) \sim (-\tau)^\beta, \quad \tau<0. 
\end{split}
\end{aligned}
\end{equation}
The important feature of this discussion is that even though there is no phase transition with temperature when $H\neq 0$, the magnetization is still amenable to scaling collapse. 

\subsection*{Scaling of the percolative conductivity}
Despite there being no analog of the thermodynamic free energy, the problem of percolating conductivity can also be cast in the above language of the critical phenomena \cite{Efros-Shklovskii_76, Straley_PRB1977, Clerc_1990, Snarskii-Book,  Hughes}. We parenthetically note that 
this conductivity percolation substantially differs from purely geometric percolation, usually defined on lattices, where the transition is related to the size of the largest cluster which is a topological property determined solely by the connectivity. The effective conductivity of a material, on the other hand, depends on the prominent low resistance path (backbone). The mapping from the continuum problem to a lattice is subtle \cite{Halperin-Feng-Sen1985, Berlyand-Golden}. 

Let us consider a two-phase composite medium having a mixture of conducting component with finite conductivity $\sigma_M$ and an insulating component with conductivity $\sigma_I=0$. There then exists a critical volume fraction $p_c$ of the conducting component such that the effective conductivity vanishes in the thermodynamic limit for $p<p_c$. For $p>p_c$ on the other hand, the conducting paths percolate through the medium resulting in non-zero effective conductivity $\sigma_e$. Near the percolation threshold $p_c$, the effective conductivity exhibits a power-law behavior \cite{Straley_PRB1977, Last-Thouless, Stauffer_book, Kirkpatrick1971}:
\begin{equation}
    \sigma_e \sim \sigma_M (p-p_c)^t ,\quad p>p_c
\end{equation}
or in reduced units,
\begin{equation}\label{sigma_p_hi_pc}
    \tilde{\sigma} \sim \epsilon^t, \quad \epsilon=p-p_c>0.
\end{equation}
$p=p_c$ is a critical point characterized by the conductivity exponent $t$ that is the analog of magnetization exponent $\beta$. 

When  $\sigma_I\neq 0$, or equivalently $h\equiv\sigma_I/\sigma_M\neq0$, the effective conductivity becomes a smooth, regular function of the metallic phase fraction $p$, without any singular behavior.
Thus $h$ plays a role analogous to the magnetic field $H$ in ferromagnetic transitions, while the reduced metallic phase fraction $\epsilon$ takes the role of the reduced temperature $\tau$. An analogy with the magnetic transition can be formalized via the mapping: $\tilde{\sigma} \leftrightarrow M$, $\epsilon \leftrightarrow \tau$ and $h \leftrightarrow H$, enabling the effective conductivity to be expressed in the standard scaling form:
\begin{equation}\label{Eqn_Scaling}
    \tilde{\sigma}(\epsilon, h)=\frac{\sigma_e}{\sigma_M}=h^u \Phi\left(\frac{\epsilon}{h^m}\right),
\end{equation}
where $\Phi$ is a universal scaling function. Note that the directions of the control parameters are opposite, while the ferromagnetic transition occurs upon decreasing temperature, the conduction in the composite emerges with increasing metallic phase fraction. This is the straightforward justification of the scaling collapse discussed in Fig. 3 of main text.

Interestingly, more can be said about the exponents $u$ and $m$ in Eq. \ref{Eqn_Scaling} above \cite{Efros-Shklovskii_76, Straley_PRB1977, Clerc_1990, Snarskii-Book,  Hughes}. 
The critical point can also be approached from below, leading to a distinct critical behavior. This alternative scenario can be realized in a conductor-superconductor composite where the constituent conductivities are $\sigma_S\rightarrow\infty$ (superconductor) and finite $\sigma_M$ (conductor). In this case, the effective conductivity diverges as the volume fraction of the superconducting component (higher conductivity component) approaches the percolation threshold from below ($p \to p_c^-$). Thus the effective conductivity follows \cite{Straley_PRB1977}

\begin{equation}
    \sigma_e \sim \sigma_M(p_c-p)^{-s}, \quad p<p_c
\end{equation}
or in reduced units,
\begin{equation}\label{sigma_p_lo_pc}
    \tilde{\sigma} \sim h(-\epsilon)^{-s}, \quad \epsilon<0.
\end{equation}
$s$ is a distinct critical exponent associated with the divergence of effective conductivity as the threshold is approached from below in the above scenario.

As discussed above a two-phase medium with both phases having finite conductivity has no singularity in $\tilde{\sigma}$. Rather a smooth transition occurs from Eq. \ref{sigma_p_lo_pc} to Eq. \ref{sigma_p_hi_pc} across a smearing region. Let this broadening of the singularity be described by a single parameter $\Delta$ which is a positive power of $h$. Then, the Eqs. \ref{sigma_p_hi_pc} and \ref{sigma_p_lo_pc} are valid in the region $|\epsilon|\gg\Delta$:
\begin{equation}\label{sigma_hi_lo}
    \begin{aligned}
        \begin{split}
            & \tilde{\sigma} \sim \epsilon^t, \quad |\epsilon|\gg\Delta, \quad \epsilon >0 \\
            & \tilde{\sigma} \sim h (-\epsilon)^{-s}, \quad |\epsilon|\gg\Delta, \quad \epsilon <0.
        \end{split}
    \end{aligned}
\end{equation}
Eq. \ref{sigma_hi_lo} and Eq. \ref{Eqn_Scaling} can be used to relate the scaling exponents $u$ and $m$ to the percolation critical exponents $t$ and $s$. The idea is as follows, far from the threshold ($|\epsilon| \gg \Delta$) the scaling form in Eq. \ref{Eqn_Scaling} must reproduce Eq. \ref{sigma_hi_lo}.
For $\epsilon>0$ and $h \rightarrow 0$, we have $\epsilon/h^{m} \rightarrow \infty$. In this limit, writing $\Phi(x) \sim x^{a}$ in Eq. \ref{Eqn_Scaling} gives
$$\tilde{\sigma} \sim h^{u}(\epsilon/h^{m})^a = h^{u-ma}\epsilon^a.$$
Matching this to the asymptotic form in Eq. \ref{sigma_hi_lo} and comparing the powers of $h$ and $\epsilon$ gives
$$a=t \quad \textrm{and}\quad u-ma = u-mt=0.$$ Hence
$$u=mt.$$
Similarly, for $\epsilon<0$ and $h\rightarrow 0$, we have $\epsilon/h^m \rightarrow -\infty$. In this limit writing $\Phi(x) \sim (-x)^b$ in Eq. \ref{Eqn_Scaling} gives
$$\tilde{\sigma} \sim h^u \left( \frac{-\epsilon}{h^m} \right)^b = h^{u-mb}(-\epsilon)^b.$$
Now, comparing the powers of $h$ and $(-\epsilon)$ in the corresponding asymptotic form in Eq. \ref{sigma_hi_lo} we have
$$b=-s \quad \textrm{and} \quad u-mb = u+ms = 1.$$
Substituting $u=mt$ into the above equation gives $m(t+s)=1.$
Thus,
$$u=\frac{t}{t+s} \quad \textrm{and} \quad  m = \frac{1}{t+s}.$$

Consequently, Eq. \ref{Eqn_Scaling} yields the form used to get the scaling collapse in the Fig. 3 of the main text, viz.,  
\begin{equation}\label{scaling_relation_conductivity}
    \tilde{\sigma}(\epsilon, h) = h^{t/(t+s)} \Phi\left(\frac{\epsilon}{h^{1/(t+s)}}\right).
\end{equation}

The scaling collapse, when $h\neq 0$,  should manifest in the crossover region $\Delta$ alluded to in Fig 3  [main text]. This is estimated to be within $|x|\lesssim 1$  in $\Phi(x)$, noting that the metal-perfect insulator and the metal-superconductor transitions correspond to  $x\gg1$ and $x\ll-1$, respectively \cite{Snarskii-Book}. Thus 
\[\Delta \approx h^{1/(t+s)}.\]

Table \ref{Table_scaling} summarizes the analogy between the magnetic and percolative conductivity transitions.

\begin{table}[!h]
\centering
\caption{Critical magnets {\it vs.} percolating conductivity}
\begin{tabular}{l l}
\toprule
\midrule
\textbf{Magnets} & \textbf{Conductivity} \\
\midrule
$M(\tau, H)$ & $\tilde{\sigma}(\epsilon, h)$ \\
$M$ & $\tilde{\sigma}$ \\
$H$ & $h = \sigma_I/\sigma_M$ \\
$\tau = (T - T_c)/T_c$ & $\epsilon = p - p_c$ \\
$M(\tau, H) = H^{1/\delta} \phi(\tau/H^{1/\beta\delta})$ & $\tilde{\sigma}(\epsilon, h) = h^{t/(t+s)} \Phi\left(\frac{\epsilon}{h^{1/(t+s)}}\right)$ \\
$M(\tau, H) = |\tau|^\beta \psi(|\tau|^{-\beta\delta}H)$ & $\tilde{\sigma}(\epsilon,h)=|\epsilon|^t\Psi(|\epsilon|^{-(t+s)}h)$ \\
 & $\text{in 2D, } t = s \approx 1.3$ \cite{Clerc_1990}\\
\bottomrule
\end{tabular}
\label{Table_scaling}
\end{table}


\begin{thebibliography}{99}
\bibitem{fn_microscopics} While we wish to emphasize the differences in the microscopics of different metal-insulator transitions, attributions like Mott-Peierls or charge-ordered are simplistic and do not quite capture the overall complexity of the transition.
\bibitem{fn_evolution} At lower ramp rates, the loops themselves do not return onto the same point due to a slow evolution of the sample.
\bibitem{fn_2D} This indication of two dimensional percolation physics is consistent with the small ($\approx 40$ nm) thickness of film where and other characteristic scales such as the channel widths and grain sizes may be expected to be larger \cite{Bergman-Stroud}.
\bibitem{fn1}While the curves in Fig. 2(a) do indeed look like magnetic hysteresis loops, taking these as signs of first-order percolation is ill-advised. For example, the axes are not conjugate variables.
\end{thebibliography}
\end{document}